\documentclass[a4paper,prd,twocolumn,preprintnumbers,superscriptaddress,nofootinbib,amsmath,amssymb]{revtex4-2}
\usepackage[dvips]{graphics}
\usepackage{color,hyperref}
\usepackage{times}
\usepackage{mathrsfs}
\hypersetup{colorlinks=true,linkcolor=blue,citecolor=cyan,filecolor=magenta,urlcolor=blue}
\usepackage{enumitem}
\usepackage{graphicx,subfigure}
\usepackage{dcolumn}
\usepackage{bm}
\usepackage{color}
\usepackage{babel}
\usepackage{orcidlink}     

\begin{document}

\title{Spinning particles in Bocharova--Bronnikov--Melnikov--Bekenstein spacetime in the presence of the scalar field}

\author{Bakhodir Shodikulov}
\email{shodiqulovbahodir0@gmail.com}
\affiliation{
Institute of Fundamental and Applied Research,
National Research University TIIAME,
Kori Niyoziy 39, Tashkent 100000, Uzbekistan
}

\author{Bobur Turimov}
\email{bturimov@astrin.uz}
\affiliation{School of Physics, Harbin Institute of Technology, Harbin 150001, People’s Republic of China}
\affiliation{
Central Asian University,
Milliy Bog Str. 264, Tashkent 111221, Uzbekistan
}
\affiliation{
University of Tashkent for Applied Sciences, Gavhar Str. 1, Tashkent 100149, Uzbekistan
}
\affiliation{
Ulugh Beg Astronomical Institute, Astronomy Str. 33, Tashkent 100052, Uzbekistan
}

\author{Ahmadjon Abdujabbarov}
\email{ahmadjon@astrin.uz}
\affiliation{School of Physics, Harbin Institute of Technology, Harbin 150001, People’s Republic of China}
\affiliation{Tashkent State Technical University, Tashkent 100095, Uzbekistan}

\author{Chengxun Yuan}
\email{yuancx@hit.edu.cn}
\affiliation{School of Physics, Harbin Institute of Technology, Harbin 150001, People’s Republic of China}


\date{December 21, 2026}

\begin{abstract}
We investigate the motion of a spinning particle interacting with the scalar field in the Bocharova--Bronnikov--Melnikov--Bekenstein (BBMB) spacetime. We derive the generalized Mathisson--Papapetrou--Dixon (MPD) equation of motion for spinning particle in the presence of the external scalar field. It has been shown that in the BBMB spacetime, the scalar interaction is incorporated through a position-dependent effective particle mass, while the spin dynamics is described within the pole--dipole approximation using the MPD equations supplemented by the Tulczyjew--Dixon condition. For equatorial motion with the particle spin perpendicular to the orbital plane, we derive expressions for the conserved energy and angular momentum, the radial equation of motion, and the corresponding effective potential for spinning particle. We analyze the influence of the particle spin and scalar-coupling parameter on circular orbits and the innermost stable circular orbit, and derive the momentum--velocity relation required to examine the causal admissibility of the particle motion.
\end{abstract}

\maketitle

\section{Introduction}

The dynamics of compact objects in strong gravitational fields constitute a cornerstone of modern astrophysics, serving as both a testbed for general relativity and a key to understanding some of the universe's most energetic phenomena. The orbital motion and evolution of particles and stellar-mass black holes around supermassive black holes are central to the study of gravitational wave emission~\cite{Abbott2016}, accretion disk physics~\cite{Novikov1973}, and the formation of relativistic jets~\cite{Blandford1977}. While the geodetic motion of structureless test particles provides a robust first approximation, the complete description of realistic astrophysical bodies necessitates a more intricate framework that accounts for their internal structure, specifically their spin angular momentum.

A classic and extensively researched topic in theoretical astrophysics is the behavior of spinning particles moving within a black hole's gravitational field. For a body with mass and spin, the non-geodesic motion deviates from that of a simple test particle due to the coupling between its intrinsic spin and the curvature of the background spacetime. This motion is typically described by the well-known Mathisson-Papapetrou-Dixon (MPD) equations, which accurately model such bodies in a general curved background while incorporating spin-curvature interactions~\cite{Dixon1974}. Despite the foundational success of the MPD formalism, a significant challenge arises from the fact that the system of equations is underdetermined; it requires an additional "spin-supplementary condition" to fix the center of mass of the body. Different choices of this condition such as the Tulczyjew-Dixon~\cite{Tulczyjew1959}, Corinaldesi-Papapetrou~\cite{Corinaldesi1951}, or Newton-Wigner~\cite{Newton1949} conditions lead to different physical interpretations and, importantly, different dynamical trajectories. Spinning test particles have been studied extensively for specific supplementary conditions and in the limit of weak fields~\cite{Bekenstein1973,Tod1976}.

In this work we adopt the Tulczyjew--Dixon condition and study equatorial motion, with the particle spin perpendicular to the orbital plane, in the presence of an external scalar field. We focus on how the spin and the scalar coupling affect the effective potential, circular orbits, the innermost stable circular orbit and the causal character of the motion. Understanding the motion of spinning bodies is also relevant to the gravitational-wave signals of extreme mass-ratio inspirals~\cite{AmaroSeaneo2007}.

The motion of a spinning particle in the spacetime of a Kerr black hole has been studied in \cite{Tod1976}. That study resulted in an exact solution for the MPD equations in the special case of motion in the equatorial plane with the particle spin perpendicular to this plane. A similar problem, the motion in the equatorial plane but with varying spin components was investigated in \cite{bini}. The motion of spinning particles in a Kerr field has also been studied in \cite{sem1,sem2} using numerical techniques and various supplementary conditions. Spatially circular orbits of spinning particle in Schwarzschild spacetime and the resulting clock effects were studied in \cite{bini2} and ultra-relativistic circular orbits were studied in \cite{ply}. The clock effects were also investigated for the Kerr black hole in \cite{gera}. The case of the motion in Reissner-Nordstr\"{o}me spacetime was studied in \cite{jant,yuan}.

The role of cosmological constant in the dynamics of particles has been investigated in the literature in different contexts. The motion of test particles in Schwarzschild-de Sitter and Schwarzschild-anti de Sitter spacetimes has been studied in \cite{hle2}. Equilibrium of spinning test particles in Schwarzschild-de Sitter spacetime has been investigated in \cite{stu1} in which it has been shown that the relevant condition (which is independent of the spin of the particle) is met only on the so called static radius where the gravitational attraction is compensated by the repulsive cosmological constant. The case of charged spinning particles in Reissner-Nordstr\"{o}m spacetime has been considered in \cite{hle1} and motion in Reissner-Nordstr\"{o}m-de Sitter spacetime has been studied in \cite{ali}. Equilibrium conditions for spinning particles in a Kerr-de Sitter spacetime was considered in \cite{hor}. A relativistic top theory has been discussed in \cite{ni1} from the point of view of the de Sitter group and some other mathematical aspects of this theory has been studied in \cite{ni2}.

The aim of the present work is to investigate the effect of the scalar field on the dynamics of spinning particles. To this end, we consider the effect of the scalar field in motion of spinning particles in a BBMB spacetime~\cite{Bocharova1970MVSFA,Bekenstein1974AP}. Prior studies have examined various facets of particle dynamics and associated physical phenomena in the BBMB spacetime. These investigations include geodesic motion~\cite{Turimov:2025PDU}, particle acceleration via the Bañados-Silk-West (BSW) mechanism~\cite{Turimov:2025}, charged-particle dynamics and ionization of thin accretion disks~\cite{Turimov:2024EPJC}, and gravitational deflection effects near a spherically symmetric black hole~\cite{Turimov:2025AJM}. The scalar field has been a subject of interest since the early stages of the development of the general theory of relativity. This interest has been revived by connecting it with the vacuum energy of a quantum field \cite{win}. It has also been echoed recently by the extensive research on dark matter for which the scalar field is the simplest candidate (see e.g \cite{Li:2012PRD}).

The paper is organized as follows: In Sect.~\ref{Sec1}, we first formulate MPD equation for a spinning particle motion in the presence of external scalar field. In Sect.~\ref{Sec2}, we concentrate on the momentum-velocity relation for spinning particle. In Sect.\ref{Sec3} and \ref{Sec4}, we apply our analysis in spinning particle in the BBMB spacetime and consider motion in the equatorial plane to derive the effective potential. In the next Sect.\ref{Sec5}, we discuss about momentum-velocity relation and causality problem. Finally, in Sect.\ref{Conclusions}, we summarizes our findings. 

\section{Scalar-coupled spinning-particle dynamics}\label{Sec1}

In this section, we formulate the dynamics of a spinning test particle interacting with an external scalar field. We first describe the standard pole--dipole degrees of freedom and obtain the corresponding equations of motion from the worldline action. The scalar interaction is then introduced through a field-dependent effective mass.

\subsection{Worldline and rotational degrees of freedom}

The trajectory of the particle is represented by a worldline $x^\mu(\lambda)$ and its tangent vector is given by
\begin{align}
u^\mu=\frac{dx^\mu}{d\lambda}\ ,
\label{eq:tangent_vector}
\end{align}
where $\lambda$ is an arbitrary parameter along the motion of spinning particle. At pole--dipole order, the particle is characterized by its four-momentum $p^\mu$ and an antisymmetric spin tensor
$S^{\mu\nu}=-S^{\nu\mu}$.

The rotational degrees of freedom are described by an orthonormal tetrad $e_A{}^\mu(\lambda)$ attached to the particle worldline. The tetrad satisfies
\begin{align}
g_{\mu\nu}e_A{}^\mu e_B{}^\nu=\eta_{AB},
\label{eq:tetrad_orthonormality}
\end{align}
where capital Latin indices refer to the local Lorentz frame. The rotation of this frame along the worldline is characterized by the angular velocity tensor
\begin{align}
\Omega^{\mu\nu}
=
\eta^{AB}e_A{}^\mu
\frac{D e_B{}^\nu}{d\lambda},
\label{eq:angular_velocity}
\end{align}
where the covariant derivative defined as
\begin{align}
\frac{D e_B{}^\nu}{d\lambda}
=
u^\rho\nabla_\rho e_B{}^\nu
=
\frac{d e_B{}^\nu}{d\lambda}
+
\Gamma^\nu{}_{\rho\sigma}
u^\rho e_B{}^\sigma.
\label{eq:tetrad_covariant_derivative}
\end{align}
Differentiating Eq.~\eqref{eq:tetrad_orthonormality} along the worldline shows that
\begin{align}
\Omega^{\mu\nu}=-\Omega^{\nu\mu}.
\label{eq:angular_velocity_antisymmetry}
\end{align}

A general covariant worldline action at pole--dipole order in the presence of the scalar field can be written as
\begin{align}
S_{\rm pp}
=
\int d\lambda\,
L\left[
g_{\mu\nu}(x),
\Phi(x),
u^\mu,
e_A{}^\mu,
\Omega^{\mu\nu}
\right].
\label{eq:general_worldline_action}
\end{align}
where $\Phi(x)$ is the scalar field. The spacetime metric and scalar field are prescribed background fields evaluated at the particle position. The momentum and spin tensor conjugate to the translational and rotational velocities are defined by
\begin{align}
p_\mu
&\equiv
\frac{\partial L}{\partial u^\mu},
\label{eq:momentum_definition}
\\
S_{\mu\nu}
&\equiv
2\frac{\partial L}{\partial\Omega^{\mu\nu}}.
\label{eq:spin_definition}
\end{align}

\subsection{Variation of the pole--dipole action}

We first consider an ordinary variation of the particle worldline,
\begin{align}
x^\mu(\lambda)
\rightarrow
x^\mu(\lambda)+\delta x^\mu(\lambda).
\label{eq:worldline_variation}
\end{align}
The corresponding variation of the tangent vector is
\begin{align}
\delta u^\mu
=
\frac{d}{d\lambda}\left(\delta x^\mu\right).
\label{eq:tangent_variation}
\end{align}
Since the background fields are evaluated on the worldline, their
variations are
\begin{align}
\delta g_{\mu\nu}
&=
\partial_\rho g_{\mu\nu}\,\delta x^\rho,
\label{eq:metric_variation}
\\
\delta\Phi
&=
\partial_\rho\Phi\,\delta x^\rho.
\label{eq:scalar_variation}
\end{align}

The tetrad is varied independently while preserving its orthonormality. Its variation changes both the orientation of the particle frame and the angular velocity $\Omega^{\mu\nu}$. In particular, the variation of the covariant derivative in Eq.~\eqref{eq:tetrad_covariant_derivative} produces terms containing derivatives of the connection. When combined with the remaining connection terms, these contributions form the Riemann curvature tensor.

The variation of the translational part of the action contains the term
\begin{align}
p_\mu\delta u^\mu
=
p_\mu
\frac{d}{d\lambda}\left(\delta x^\mu\right).
\label{eq:momentum_variation_term}
\end{align}
After integration by parts, this term contributes the covariant derivative of the momentum. Similarly, the variation of the rotational part produces both the evolution equation for the spin tensor and the spin--curvature force.

Requiring the variations of the worldline and tetrad to vanish at the endpoints, the first variation of the action can be written in the form
\begin{align}
\delta S_{\rm pp}
={}&
\int d\lambda
\bigg\{
\bigg[
-\frac{Dp_\mu}{d\lambda}
-\frac{1}{2}
R_{\mu\nu\alpha\beta}
u^\nu S^{\alpha\beta}
+
\frac{\partial L}{\partial\Phi}
\nabla_\mu\Phi
\bigg]\delta x^\mu
\nonumber\\
&\hspace{1.0cm}
+
\frac{1}{2}
\bigg[
-\frac{DS_{\mu\nu}}{d\lambda}
+
2p_{[\mu}u_{\nu]}
\bigg]
\delta\vartheta^{\mu\nu}
\bigg\}.
\label{eq:first_variation}
\end{align}
Here, $\delta\vartheta^{\mu\nu}$ denotes the independent infinitesimal rotation of the particle tetrad. It appears only in the final variation and will not be needed explicitly in the subsequent analysis.

Since the worldline and rotational variations are independent, the stationarity condition $\delta S_{\rm pp}=0$ gives
\begin{align}
&\frac{Dp^\mu}{d\lambda}
=
-\frac{1}{2}
R^\mu{}_{\nu\alpha\beta}
u^\nu S^{\alpha\beta}
+
\frac{\partial L}{\partial\Phi}
\nabla^\mu\Phi,
\label{eq:general_momentum_equation}
\\
&\frac{DS^{\mu\nu}}{d\lambda}
=
p^\mu u^\nu-p^\nu u^\mu.
\label{eq:general_spin_equation}
\end{align}
The first term on the right-hand side of Eq.~\eqref{eq:general_momentum_equation} is the usual spin--curvature force. The second term represents the force caused by the explicit dependence of the particle Lagrangian on the external scalar field.

The scalar field does not carry spacetime or Lorentz indices. Consequently, a scalar interaction that does not contain direct spin-dependent operators produces no independent torque term. The spin equation therefore retains the standard MPD form given by Eq.~\eqref{eq:general_spin_equation}.

\subsection{Scalar-dependent effective mass}

We now specify how the scalar field enters the particle action. The interaction is introduced through a scalar-dependent effective mass~\cite{Turimov:2025}
\begin{align}
m_\star(\Phi)=m\left(1+g_s\Phi\right)\ .
\label{eq:effective_mass_linear}
\end{align}
Here, $g_s$ controls the strength of the direct interaction between the test particle and the background scalar field. For $g_s=0$, the effective mass reduces to the constant bare mass.

To implement the mass-shell constraint and select the representative center-of-mass worldline, we employ the first-order form of the pole--dipole action as follows~\cite{Hanson:1974AP,Arnowitt:1962GRG}
\begin{align}
S_{\rm pp}
=
\int d\lambda
\bigg[
&p_\mu u^\mu
+\frac{1}{2}S_{\mu\nu}\Omega^{\mu\nu}
-\frac{\alpha}{2}
\left(p_\mu p^\mu+m_\star^2\right)
\nonumber\\
&-\chi_\mu S^{\mu\nu}p_\nu
\bigg],
\label{eq:first_order_action}
\end{align}
where $\alpha(\lambda)$ and $\chi_\mu(\lambda)$ are Lagrange multipliers. Varying the action in \eqref{eq:first_order_action} with respect to $\alpha$ allows to write
\begin{align}
p_\mu p^\mu=-m_\star^2\ ,
\label{eq:mass_shell_condition}
\end{align}
while varying with respect to $\chi_\mu$ gives the Tulczyjew--Dixon spin supplementary condition
\begin{align}
S^{\mu\nu}p_\nu=0\ .
\label{eq:TD_condition}
\end{align}
The mass-shell relation differs from the standard constant-mass condition because the norm of the momentum now depends on the local value of the scalar field.

Variation of Eq.~\eqref{eq:first_order_action} with respect to $p_\mu$ gives
\begin{align}
u^\mu
=
\alpha p^\mu
+\chi_\nu S^{\nu\mu}.
\label{eq:momentum_constraint}
\end{align}
Contracting this equation with $p_\mu$ and using Eqs.~\eqref{eq:mass_shell_condition} and \eqref{eq:TD_condition}, one finds
\begin{align}
-p_\mu u^\mu
=
\alpha m_\star^2.
\label{eq:momentum_velocity_projection}
\end{align}
Defining
\begin{align}
N\equiv-p_\mu u^\mu,
\label{eq:N_definition}
\end{align}
we obtain
\begin{align}
\alpha=\frac{N}{m_\star^2}.
\label{eq:alpha_relation}
\end{align}

The scalar dependence of the first-order Lagrangian is entirely contained in the mass-shell term. Therefore,
\begin{align}
\frac{\partial L}{\partial\Phi}
&=
-\frac{\alpha}{2}
\frac{d m_\star^2}{d\Phi}=
-\alpha m_\star
\frac{d m_\star}{d\Phi}.
\label{eq:L_scalar_derivative}
\end{align}
Using the chain rule,
\begin{align}
\nabla^\mu m_\star
=
\frac{d m_\star}{d\Phi}\nabla^\mu\Phi,
\label{eq:mass_gradient}
\end{align}
the scalar contribution appearing in Eq.~\eqref{eq:general_momentum_equation} becomes
\begin{align}
\frac{\partial L}{\partial\Phi}\nabla^\mu\Phi
=
-\alpha m_\star\nabla^\mu m_\star.
\label{eq:scalar_force_alpha}
\end{align}
Consequently, the momentum equation reads
\begin{align}
\frac{Dp^\mu}{d\lambda}
=
-\frac{1}{2}
R^\mu{}_{\nu\alpha\beta}
u^\nu S^{\alpha\beta}
-\alpha m_\star\nabla^\mu m_\star.
\label{eq:modified_mpd_alpha}
\end{align}
Substituting Eq.~\eqref{eq:alpha_relation} yields
\begin{align}
\frac{Dp^\mu}{d\lambda}
=
-\frac{1}{2}
R^\mu{}_{\nu\alpha\beta}
u^\nu S^{\alpha\beta}
-\frac{N}{m_\star}\nabla^\mu m_\star.
\label{eq:modified_mpd_general}
\end{align}

\subsection{Modified MPD system}

In general, the parameter $\lambda$ is arbitrary. Under a change of parametrization, the tangent vector and the quantity $N=-p_\mu u^\mu$ are rescaled in the same manner. We fix this freedom by adopting the momentum-normalized parametrization
\begin{align}
N=m_\star.
\label{eq:momentum_normalized_parameter}
\end{align}
This choice implies
\begin{align}
\alpha=\frac{1}{m_\star},
\label{eq:alpha_fixed}
\end{align}
and reduces Eq.~\eqref{eq:modified_mpd_general} to
\begin{align}
\frac{Dp^\mu}{d\lambda}
=
-\frac{1}{2}
R^\mu{}_{\nu\alpha\beta}
u^\nu S^{\alpha\beta}
-\nabla^\mu m_\star.
\label{eq:modified_mpd_momentum}
\end{align}

The complete scalar-modified MPD system employed in the remainder of
this work is therefore
\begin{align}
&\frac{Dp^\mu}{d\lambda}
=
-\frac{1}{2}
R^\mu{}_{\nu\alpha\beta}
u^\nu S^{\alpha\beta}
-\nabla^\mu m_\star,
\label{eq:modified_mpd_1}
\\
&\frac{DS^{\mu\nu}}{d\lambda}
=
p^\mu u^\nu-p^\nu u^\mu,
\label{eq:modified_mpd_2}
\\
&p_\mu p^\mu
=
-m_\star^2,
\label{eq:modified_mpd_3}
\\
&S^{\mu\nu}p_\nu
=
0.
\label{eq:modified_mpd_4}
\end{align}

One has to emphasis that the first term on the right-hand side of Eq.~\eqref{eq:modified_mpd_1} describes the interaction between the particle spin and the spacetime curvature. The second term is the force generated by the spatial variation of the scalar-dependent effective mass. In the limit $g_s\rightarrow0$, the effective mass becomes constant, the scalar force vanishes, and the standard MPD equations are recovered. In addition, the scalar interaction also modifies the momentum contraction appearing in Eq.~\eqref{eq:modified_mpd_3}.

\section{Momentum--velocity relation}\label{Sec2}

For a structureless particle, the four-momentum is parallel to the
tangent vector of the worldline. This relation does not generally hold
for a spinning particle because the interaction between the spin and
the spacetime curvature generates a nonvanishing hidden momentum.
The presence of a scalar-dependent effective mass introduces an
additional contribution to this relation. Therefore, the tangent
vector $u^\mu$ must be determined independently from the dynamical
momentum $p^\mu$.

\subsection{Differentiation of the supplementary condition}

We begin with the Tulczyjew--Dixon spin supplementary condition,
\begin{align}
S^{\mu\nu}p_\nu=0\ .
\label{eq:TD_condition_velocity}
\end{align}
Taking its covariant derivative along the particle worldline gives
\begin{align}
\frac{D}{d\lambda}
\left(S^{\mu\nu}p_\nu\right)=0\ ,
\label{eq:derivative_TD}
\end{align}
or, equivalently,
\begin{align}
\frac{DS^{\mu\nu}}{d\lambda}p_\nu
+
S^{\mu\nu}\frac{Dp_\nu}{d\lambda}
=0\ .
\label{eq:expanded_derivative_TD}
\end{align}
Using the spin evolution equation,
\begin{align}
\frac{DS^{\mu\nu}}{d\lambda}
=
p^\mu u^\nu-p^\nu u^\mu,
\end{align}
the first term in Eq.~\eqref{eq:expanded_derivative_TD} becomes
\begin{align}
\frac{DS^{\mu\nu}}{d\lambda}p_\nu
&=
\left(p^\mu u^\nu-p^\nu u^\mu\right)p_\nu
\nonumber\\
&=
p^\mu\left(p_\nu u^\nu\right)
-
\left(p_\nu p^\nu\right)u^\mu.
\label{eq:spin_term_contraction}
\end{align}
Introducing
\begin{align}
N\equiv-p_\mu u^\mu
\label{eq:N_velocity}
\end{align}
and using the mass-shell relation \eqref{eq:mass_shell_condition}, Eq.~\eqref{eq:spin_term_contraction} reduces to
\begin{align}
\frac{DS^{\mu\nu}}{d\lambda}p_\nu
=
-Np^\mu+m_\star^2u^\mu.
\label{eq:spin_term_result}
\end{align}

The covariant form of the momentum equation with the lower index is
\begin{align}
\frac{Dp_\nu}{d\lambda}
=
-\frac{1}{2}
R_{\nu\rho\alpha\beta}
u^\rho S^{\alpha\beta}
-\nabla_\nu m_\star.
\label{eq:lower_momentum_equation}
\end{align}
Consequently,
\begin{align}
S^{\mu\nu}\frac{Dp_\nu}{d\lambda}
=
-\frac{1}{2}
S^{\mu\nu}
R_{\nu\rho\alpha\beta}
S^{\alpha\beta}u^\rho
-
S^{\mu\nu}\nabla_\nu m_\star.
\label{eq:momentum_term_result}
\end{align}

Substituting Eqs.~\eqref{eq:spin_term_result} and
\eqref{eq:momentum_term_result} into
Eq.~\eqref{eq:expanded_derivative_TD}, we obtain
\begin{align}
m_\star^2u^\mu-\frac{1}{2}S^{\mu\nu}R_{\nu\rho\alpha\beta}S^{\alpha\beta}u^\rho=Np^\mu+S^{\mu\nu}\nabla_\nu m_\star\ .
\label{eq:velocity_relation_expanded}
\end{align}
This equation determines the tangent vector in terms of the momentum, the spin tensor, the spacetime curvature, and the gradient of the effective mass.

\subsection{Linear form of the momentum--velocity relation}

It is convenient to define the mixed tensor
\begin{align}
K^\mu{}_\rho
\equiv
m_\star^2\delta^\mu{}_\rho
-
\frac{1}{2}
S^{\mu\nu}
R_{\nu\rho\alpha\beta}
S^{\alpha\beta},
\label{eq:K_tensor}
\end{align}
and the vector
\begin{align}
W^\mu
\equiv
Np^\mu
+
S^{\mu\nu}\nabla_\nu m_\star.
\label{eq:W_vector}
\end{align}
The momentum--velocity relation can then be written in the compact form
\begin{align}
K^\mu{}_\rho u^\rho=W^\mu.
\label{eq:matrix_velocity_relation}
\end{align}

Provided that the matrix $K^\mu{}_\rho$ is nonsingular, the tangent vector is formally given by
\begin{align}
u^\mu
=
\left(K^{-1}\right)^\mu{}_\rho W^\rho.
\label{eq:inverse_velocity_relation}
\end{align}
Thus, the four-velocity is generally not parallel to the four-momentum. The deviation from proportionality is generated by two contributions: the spin--curvature term contained in $K^\mu{}_\rho$ and the scalar-gradient term contained in $W^\mu$.

In the momentum-normalized parametrization adopted in Sec.~\ref{Sec1}, one has
\begin{align}
N=m_\star.
\label{eq:N_mass_gauge_velocity}
\end{align}
Therefore,
\begin{align}
W^\mu
=
m_\star p^\mu
+
S^{\mu\nu}\nabla_\nu m_\star.
\label{eq:W_mass_gauge}
\end{align}

\subsection{Dimensionless form}

For the subsequent analysis, it is convenient to introduce the dimensionless quantities
\begin{align}
m_\star=m\mu,
\qquad
p^\mu=m\,\bar p^\mu,
\qquad
S^{\mu\nu}=m\,\bar S^{\mu\nu},
\nonumber\\
N&=m n.
\label{eq:dimensionless_definitions}
\end{align}
After dividing Eq.~\eqref{eq:velocity_relation_expanded} by $m^2$, we
obtain
\begin{align}
\bigg[
\mu^2\delta^\mu{}_\rho
&-
\frac{1}{2}
\bar S^{\mu\nu}
R_{\nu\rho\alpha\beta}
\bar S^{\alpha\beta}
\bigg]u^\rho=n\bar p^\mu+\bar S^{\mu\nu}\nabla_\nu\mu.
\label{eq:dimensionless_velocity_relation}
\end{align}
For simplicity, the bars will be omitted in the remainder of the paper. Accordingly, we write
\begin{align}
K^\mu{}_\rho
=
\mu^2\delta^\mu{}_\rho
-
\frac{1}{2}
S^{\mu\nu}
R_{\nu\rho\alpha\beta}
S^{\alpha\beta},
\label{eq:dimensionless_K}
\end{align}
and
\begin{align}
W^\mu
=
np^\mu
+
S^{\mu\nu}\nabla_\nu\mu.
\label{eq:dimensionless_W}
\end{align}
In the momentum-normalized parametrization,
\begin{align}
n=\mu.
\label{eq:dimensionless_mass_gauge}
\end{align}

As a consistency check, in the spinless limit $S^{\mu\nu}\rightarrow0$, Eq.~\eqref{eq:dimensionless_velocity_relation}
reduces to
\begin{align}
\mu^2u^\mu=np^\mu.
\label{eq:spinless_velocity_relation_general}
\end{align}
Using $n=\mu$, one recovers
\begin{align}
u^\mu=\frac{p^\mu}{\mu},
\label{eq:spinless_velocity_relation}
\end{align}
or, before introducing dimensionless variables,
\begin{align}
p^\mu=m_\star u^\mu.
\label{eq:standard_momentum_velocity}
\end{align}
Therefore, the usual momentum--velocity relation is recovered when the particle spin vanishes.

\section{BBMB black-hole background}\label{Sec3}

Before studying the motion of the scalar-coupled spinning particle, we briefly introduce the underlying gravitational theory and the BBMB black-hole solution. It is important to distinguish the background action from the particle action discussed in Sec.~\ref{Sec1}. The background action determines the spacetime metric $g_{\mu\nu}$ and scalar field $\Phi$, whereas the worldline action $S_{\rm pp}$ determines the dynamics of the test particle in this prescribed background.

\subsection{Einstein gravity with a conformally coupled scalar field}

The BBMB black hole is a solution of Einstein gravity coupled nonminimally to a massless scalar field. The action of the theory is \cite{Bocharova1970MVSFA,Bekenstein1974AP}
\begin{align}
S=
\int d^4x\,\sqrt{-g}
\left[
\frac{R}{2\kappa}
-\frac{1}{2}\nabla_\mu\Phi\nabla^\mu\Phi
-\frac{1}{2}\xi R\Phi^2
\right]\ ,\label{eq:BBMB_action}
\end{align}
where $R$ is the Ricci scalar, $\Phi$ is the background scalar field, and $\kappa=8\pi G$ is the Einstein constant and $\xi$ is the nonminimal scalar coupling constant of the given theory.

The first term in Eq.~\eqref{eq:BBMB_action} is the usual Einstein--Hilbert term. The second term is the canonical kinetic term of a massless scalar field. The last term describes the nonminimal interaction between the scalar field and the spacetime curvature. Note that the action \eqref{eq:BBMB_action} is invariant under the following transformations
\begin{align}
g_{\mu\nu}
\longrightarrow
\widetilde{g}_{\mu\nu}
=
\Omega^2(x)g_{\mu\nu}\ ,
\quad
\Phi\longrightarrow\widetilde{\Phi}
=
\Omega^{-1}(x)\Phi\ ,
\label{eq:conformal_transformation}
\end{align}
in particular, in the massless scalar sector of the action preserves its form, up to a boundary contribution.

\subsection{Static and spherically symmetric solution}

We now consider a static and spherically symmetric spacetime in Einstein gravity with a conformally coupled scalar field. It was first found by Bocharova, Bronnikov and Melnikov and independently by Bekenstein for the particular value of coupling constant $\xi=1/6$. Therefore, the solution is called the BBMB spacetime and the line element is described as~\cite{Bocharova1970MVSFA,Bekenstein1974AP} 
\begin{align}
ds^2=-f(r)\,dt^2+\frac{dr^2}{f(r)}+r^2(d\theta^2+\sin^2\theta\,d\phi^2)\ ,
\label{eq:BBMB_metric_ansatz}
\end{align}
where the metric function is
\begin{align}
f(r)=\left(1-\frac{M}{r}\right)^2=1-\frac{2M}{r}+\frac{M^2}{r^2},
\label{eq:BBMB_metric_function}
\end{align}
and the scalar field is
\begin{align}
\Phi(r)
=
\pm
\sqrt{\frac{6}{\kappa}}\,
\frac{M}{r-M}\ .
\label{eq:BBMB_scalar_solution}
\end{align}
Here, $M$ is the gravitational mass of the black hole. In the following, we choose the positive branch of the scalar field. The metric function has a double root at $r_{\rm h}=M$ which represents the event horizon of the BBMB black hole. The spacetime geometry has the same functional form as the extremal Reissner--Nordstr\"om metric. However, there is no electromagnetic charge in the original BBMB solution; the $M^2/r^2$ term is supported by the conformally coupled scalar field.

The associated scalar field behaves asymptotically
\begin{align}
\Phi(r)
\simeq
\sqrt{\frac{6}{\kappa}}\frac{M}{r},
\qquad
r\rightarrow\infty,
\end{align}
but diverges at $r=M$. This divergence is a characteristic feature of the BBMB solution, whereas the metric itself remains regular at the horizon in the usual static-coordinate sense.

The background scalar field introduced here enters the test-particle dynamics through the effective mass
\begin{align}
m_\star(r)
=
m\left[1+g_s\Phi(r)\right].
\label{eq:BBMB_particle_effective_mass}
\end{align}
The explicit study of equatorial spinning-particle motion in this background will be presented in the following subsection.

\subsection{Equatorial dynamics of the spinning particle}
\label{subsec:equatorial_dynamics}

We now consider the motion of a scalar-coupled spinning test particle in the BBMB background introduced above. The effective particle mass is given as
\begin{align}
m_*=m\left(1+\frac{g_sM}{r-M}\right)\ .
\label{eq:bbmb_mu_explicit}
\end{align}
Notice that, here we have redefined the coupling constant as $g_s\to g_s\sqrt{6/\kappa}$. The effective-mass function must remain positive and nonvanishing along the particle trajectory,
\begin{align}
m_*>0.
\label{eq:mu_positivity}
\end{align}

At spatial infinity, the BBMB scalar field vanishes and hence
\begin{align}
\lim_{r\rightarrow\infty}m_*=m\ ,
\label{eq:mu_asymptotic}
\end{align}
and near the horizon $r=M$, however, the scalar field and the effective-mass function diverge for a nonvanishing scalar coupling.

For $g_s\geq0$, one has
\begin{align}
m_*>0\ , \qquad r>M\ ,
\label{eq:mu_positive_gs}
\end{align}
and no zero of the effective mass occurs outside the horizon. For $g_s<0$, the function $m_*$ vanishes at
\begin{align}
r_*=M\left(1-g_s\right),
\label{eq:mu_zero_radius}
\end{align}
which lies outside the horizon. In this case, the physical domain of the present model is restricted to
\begin{align}
r>r_*,
\qquad g_s<0,
\label{eq:negative_gs_domain}
\end{align}
where $m_*>0$. The region $M<r\leq r_*$ is excluded because the effective mass becomes nonpositive and $\sigma(r)$ diverges at $r=r_*$.

The Eq.~\eqref{eq:modified_mpd_4} is the Tulczyjew--Dixon spin supplementary condition. It selects the representative center-of-mass worldline and ensures that the spin tensor has only three independent physical degrees of freedom. The four-momentum and the tangent vector are not generally parallel. Their relation is determined by the expression derived in Sec.~\ref{Sec2},
\begin{align}
K^\mu{}_\rho u^\rho=W^\mu,
\label{eq:bbmb_momentum_velocity_reference}
\end{align}
where
\begin{align}
K^\mu{}_\rho
&=
m_\star^2\delta^\mu{}_\rho
-
\frac{1}{2}
S^{\mu\nu}
R_{\nu\rho\alpha\beta}
S^{\alpha\beta},
\label{eq:bbmb_K_again}
\\
W^\mu
&=
m_\star p^\mu
+
S^{\mu\nu}\nabla_\nu m_\star.
\label{eq:bbmb_W_again}
\end{align}
The explicit components of this relation will be considered after the momentum components have been determined. For simplicity, we restrict the particle motion to the equatorial plane,
\begin{align}
\theta=\frac{\pi}{2},
\qquad
p^\theta=0,
\qquad
u^\theta=0.
\label{eq:equatorial_conditions_bbmb}
\end{align}
The particle spin is assumed to be perpendicular to the orbital plane,
and hence aligned or anti-aligned with the symmetry axis.

Under the Tulczyjew--Dixon condition, the spin tensor can equivalently
be represented by the spin four-vector
\begin{align}
\mathcal{S}^\mu
=
-\frac{1}{2m_\star}
\varepsilon^{\mu\nu\alpha\beta}
p_\nu S_{\alpha\beta},
\label{eq:spin_vector_definition}
\end{align}
where $\varepsilon^{\mu\nu\alpha\beta}$ is the four-dimensional
Levi-Civita tensor, with
\begin{align}
\varepsilon^{tr\theta\phi}
=-
\frac{1}{\sqrt{-g}}.
\label{eq:levi_civita_convention}
\end{align}
The inverse relation is
\begin{align}
S^{\mu\nu}
=
\frac{1}{m_\star}
\varepsilon^{\mu\nu\alpha\beta}
p_\alpha\mathcal{S}_\beta.
\label{eq:inverse_spin_relation}
\end{align}
The spin vector is orthogonal to the momentum,
\begin{align}
p_\mu\mathcal{S}^\mu=0,
\label{eq:spin_momentum_orthogonality}
\end{align}
as follows directly from its definition.

The invariant spin magnitude is defined by
\begin{align}
\mathcal{S}^2
\equiv
\mathcal{S}_\mu\mathcal{S}^\mu
=
\frac{1}{2}S_{\mu\nu}S^{\mu\nu}.
\label{eq:spin_magnitude_definition}
\end{align}
Using the spin evolution equation and the Tulczyjew--Dixon condition,
one finds
\begin{align}
\frac{D\mathcal{S}^2}{d\lambda}
&=
S_{\mu\nu}
\frac{DS^{\mu\nu}}{d\lambda}
\nonumber\\
&=
S_{\mu\nu}
\left(
p^\mu u^\nu-p^\nu u^\mu
\right)
\nonumber\\
&=
2S_{\mu\nu}p^\mu u^\nu
=0.
\label{eq:spin_magnitude_conservation_bbmb}
\end{align}
Therefore, the spin magnitude is conserved along the particle
trajectory.

We introduce the signed specific-spin parameter $s$ through
\begin{align}
\mathcal{S}^2=m^2s^2.
\label{eq:s_constant_definition}
\end{align}
Since the bare mass $m$ is constant and $\mathcal{S}^2$ is conserved,
$s$ is also constant. The sign of $s$ distinguishes the two possible
spin orientations: $s>0$ and $s<0$ correspond to anti-aligned and
aligned configurations, respectively.

For equatorial motion, the spin vector can consequently be chosen as
\begin{align}
\mathcal{S}^\mu
=
\frac{ms}{r}
\left(0,0,1,0\right).
\label{eq:aligned_spin_vector}
\end{align}
Indeed, on the equatorial plane,
\begin{align}
\mathcal{S}_\mu\mathcal{S}^\mu
=
g_{\theta\theta}
\left(\mathcal{S}^\theta\right)^2
=
r^2\left(\frac{ms}{r}\right)^2
=
m^2s^2.
\end{align}

Although $s$ is constant, the spin length measured relative to the
effective mass is position dependent. We therefore define
\begin{align}
\sigma(r)\equiv\frac{\mathcal{S}}{m_\star(r)}=\frac{s}{\mu(r)}\ .
\label{eq:sigma_definition_bbmb}
\end{align}
The function $\sigma(r)$ may be interpreted as the effective specific
spin of the particle. Its radial dependence originates entirely from
the scalar-dependent effective mass. In the absence of the scalar
interaction,
\begin{align}
g_s=0
\quad\Longrightarrow\quad
\mu=1,
\qquad
\sigma=s.
\label{eq:sigma_scalar_free_limit}
\end{align}

Note that condition (\ref{eq:negative_gs_domain}) ensures that $m_\star$ can be interpreted as a positive effective particle mass. It is also required for the effective specific-spin parameter $\sigma$ to remain finite. We therefore restrict the particle motion to the region outside the event horizon in which $m_*$ is positive and finite.

Using Eq.~\eqref{eq:inverse_spin_relation}, together with
Eq.~\eqref{eq:aligned_spin_vector}, the nonvanishing components of the
spin tensor are
\begin{align}
S^{tr}
&=
\frac{\sigma(r)}{r}\,p_\phi,
\label{eq:spin_component_tr}
\\
S^{t\phi}
&=-
\frac{\sigma(r)}{r}\,p_r,
\label{eq:spin_component_tphi}
\\
S^{r\phi}
&=
\frac{\sigma(r)}{r}\,p_t.
\label{eq:spin_component_rphi}
\end{align}
All components containing a $\theta$ index vanish,
\begin{align}
S^{t\theta}
=
S^{r\theta}
=
S^{\theta\phi}
=
0.
\label{eq:theta_spin_components_zero}
\end{align}

In the coordinate ordering $(t,r,\theta,\phi)$, the spin tensor
therefore takes the form
\begin{align}
S^{\mu\nu}
=
\begin{pmatrix}
0
&
\dfrac{\sigma p_\phi}{r}
&
0
&
-\dfrac{\sigma p_r}{r}
\\[0.3cm]
-\dfrac{\sigma p_\phi}{r}
&
0
&
0
&
\dfrac{\sigma p_t}{r}
\\[0.3cm]
0
&
0
&
0
&
0
\\[0.3cm]
\dfrac{\sigma p_r}{r}
&
-\dfrac{\sigma p_t}{r}
&
0
&
0
\end{pmatrix}.
\label{eq:spin_tensor_matrix_bbmb}
\end{align}
These components automatically satisfy
$S^{\mu\nu}p_\nu=0$.

\subsubsection{Conserved energy and angular momentum}

For a spinning particle, a spacetime Killing vector $\xi^\mu$
generates the quantity
\begin{align}
\mathcal{C}_{\xi}
=
p_\mu\xi^\mu
+
\frac{1}{2}
S^{\mu\nu}\nabla_\mu\xi_\nu.
\label{eq:killing_conserved_quantity}
\end{align}
Using the modified momentum equation, its derivative along the
worldline is
\begin{align}
\frac{d\mathcal{C}_{\xi}}{d\lambda}
=
-\xi^\mu\nabla_\mu m_\star.
\label{eq:killing_quantity_derivative}
\end{align}
Thus, the quantity $\mathcal{C}_{\xi}$ remains conserved whenever the
effective mass shares the symmetry generated by $\xi^\mu$,
\begin{align}
\xi^\mu\nabla_\mu m_\star=0.
\label{eq:mass_symmetry_condition}
\end{align}

The BBMB scalar field, and consequently $m_\star(r)$, depend only on
the radial coordinate. Therefore, they are invariant under time
translations and rotations around the symmetry axis. The associated
Killing vectors are
\begin{align}
\xi_{(t)}^\mu=(1,0,0,0),
\qquad
\xi_{(\phi)}^\mu=(0,0,0,1).
\label{eq:BBMB_Killing_vectors_dynamics}
\end{align}
They generate the conserved particle energy $E$ and axial angular
momentum $L$.

For the timelike Killing vector, Eq.~\eqref{eq:killing_conserved_quantity}
gives
\begin{align}
p_t
-
\frac{1}{2}
g_{tt}'S^{tr}
=
-E,
\label{eq:energy_conservation_physical}
\end{align}
where a prime denotes differentiation with respect to $r$. For the
axial Killing vector, one obtains
\begin{align}
p_\phi
+
\frac{1}{2}
g_{\phi\phi}'S^{r\phi}
=
L.
\label{eq:angular_conservation_physical}
\end{align}

We now divide the momentum components and conserved quantities by the
bare particle mass and introduce
\begin{align}
e\equiv\frac{E}{m},
\qquad
\ell\equiv\frac{L}{m}.
\label{eq:specific_constants_definition}
\end{align}
For simplicity, the same symbols $p_\mu$ will be used for the
rescaled momentum components $p_\mu/m$.

Substituting Eqs.~\eqref{eq:spin_component_tr} and
\eqref{eq:spin_component_rphi} into
Eqs.~\eqref{eq:energy_conservation_physical} and
\eqref{eq:angular_conservation_physical}, respectively, gives
\begin{align}
p_t-\sigma A(r)p_\phi
&=
-e,
\label{eq:energy_linear_equation}
\\
p_\phi+\sigma B(r)p_t
&=
\ell,
\label{eq:angular_linear_equation}
\end{align}
where
\begin{align}
A(r)\equiv\frac{g_{tt}'(r)}{2r},
\qquad
B(r)\equiv\frac{g_{\phi\phi}'(r)}{2r}\ .
\label{eq:A_B_definitions}
\end{align}
For the BBMB metric, $g_{tt}=-f(r)$, $g_{\phi\phi}=r^2$, and therefore
\begin{align}
A(r)&=-\frac{f'(r)}{2r}=-\frac{M(r-M)}{r^4},
\label{eq:A_BBMB_explicit}
\\
B(r)&=1.
\label{eq:B_BBMB_explicit}
\end{align}

It is convenient to define
\begin{align}
G(r)\equiv-A(r)B(r)
=
\frac{M(r-M)}{r^4},
\label{eq:G_definition_bbmb}
\end{align}
and
\begin{align}
\mathcal{D}(r)
\equiv
1-\sigma^2(r)G(r).
\label{eq:D_definition_bbmb}
\end{align}
Since
\begin{align}
1+\sigma^2AB
=
1-\sigma^2G
=
\mathcal{D},
\end{align}
solving Eqs.~\eqref{eq:energy_linear_equation} and
\eqref{eq:angular_linear_equation} gives
\begin{align}
p_t
&=
\frac{-e+\sigma A \ell}
{\mathcal{D}},
\label{eq109}
\\
p_\phi
&=
\frac{\ell+\sigma B e}
{\mathcal{D}}.
\label{eq110}
\end{align}
For the BBMB geometry, $B=1$, and hence
\begin{align}
p_\phi
=
\frac{\ell+\sigma e}
{\mathcal{D}}.
\label{eq111}
\end{align}
In the joint spinless and scalar-decoupling limit,
\begin{align}
s\rightarrow0,
\qquad
g_s\rightarrow0,
\end{align}
one has
\begin{align}
\sigma\rightarrow0\ ,
\qquad
\mathcal{D}\rightarrow1\ ,
\end{align}
and the standard relations
\begin{align}
p_t=-e,
\qquad
p_\phi=\ell
\label{eq:spinless_conserved_momenta}
\end{align}
are recovered. The remaining radial momentum component is determined from the
mass-shell condition \eqref{eq:mass_shell_condition}. This will lead
to the radial equation of motion and the corresponding effective
potential.

\subsubsection{Radial equation and effective potential}
\label{subsubsec:radial_effective_potential}

Having determined the temporal and azimuthal components of the
momentum, we now obtain the radial momentum from the mass-shell
condition. After rescaling the momentum by the constant bare mass
$m$, motion in the equatorial plane, $p^\theta=0$, takes a form:
\begin{align}
-\frac{p_t^2}{f}
+
fp_r^2
+
\frac{p_\phi^2}{r^2}
=
-\mu^2.
\label{eq:mass_shell_expanded}
\end{align}
Solving this equation for the covariant radial momentum gives
\begin{align}
p_r^2
=
\frac{
r^2p_t^2
-fp_\phi^2
-fr^2\mu^2
}{
f^2r^2
}.
\label{eq:pr_before_substitution}
\end{align}

The temporal and azimuthal momentum components obtained above are
\begin{align}
p_t
&=
\frac{-e+\sigma A \ell}{\mathcal{D}},
\label{eq:pt_radial_reference}
\\
p_\phi
&=
\frac{\ell+\sigma B e}{\mathcal{D}},
\label{eq:pphi_radial_reference}
\end{align}
Substitution of Eqs.~\eqref{eq:pt_radial_reference} and
\eqref{eq:pphi_radial_reference} into
Eq.~\eqref{eq:pr_before_substitution} yields
\begin{align}
p_r^2
=
\frac{\mathcal{R}(r)}
{f^2r^2\mathcal{D}^2},
\label{eq:pr_final}
\end{align}
where the radial function is
\begin{align}
\mathcal{R}(r)
={}&
r^2\left(e-\sigma A \ell\right)^2
-f\left(\ell+\sigma B e\right)^2
\nonumber\\
&-
fr^2\mu^2
\left(1-\sigma^2G\right)^2.
\label{eq:radial_function}
\end{align}
All quantities appearing in Eq.~\eqref{eq:radial_function}, namely $f$, $m_*$, $\sigma$, $A$, $B$, and $G$, are functions of the radial coordinate.

Since
\begin{align}
p^r=g^{rr}p_r=fp_r,
\label{eq:contravariant_radial_momentum}
\end{align}
the radial equation may equivalently be written as
\begin{align}
\left(p^r\right)^2
=
\frac{\mathcal{R}(r)}
{r^2\mathcal{D}^2}.
\label{eq:pr_contravariant_final}
\end{align}
The allowed region of the particle motion is consequently determined
by
\begin{align}
\mathcal{R}(r)\geq0,
\label{eq:allowed_motion_condition}
\end{align}
provided that
\begin{align}
m_*>0,
\qquad
\mathcal{D}(r)\neq0.
\label{eq:radial_regular_conditions}
\end{align}

The momentum--velocity relation derived in Sec.~\ref{Sec2} shows that, for the equatorial aligned-spin configuration, the radial velocity can be written in the form:
\begin{align}
u^r
=
\mathcal{F}(r,e,\ell,s,g_s)\,p^r,
\label{eq:ur_pr_proportionality}
\end{align}
where $\mathcal{F}$ is finite and nonzero within the physically
admissible domain. Therefore, away from singular configurations, the
zeros of $u^r$ and $p^r$ coincide. Radial turning points are thus
determined by
\begin{align}
p^r=0
\qquad\Longleftrightarrow\qquad
\mathcal{R}(r)=0.
\label{eq:turning_point_condition}
\end{align}

The radial function is quadratic in the conserved specific energy
$e$. It can be expressed as
\begin{align}
\mathcal{R}(r)
=
\mathcal{A}_2(r)e^2
+
\mathcal{A}_1(r)e
+
\mathcal{A}_0(r),
\label{eq:radial_quadratic_energy}
\end{align}
where
\begin{align}
\mathcal{A}_2(r)
&=
r^2-fB^2\sigma^2,
\label{eq:radial_A2}
\\
\mathcal{A}_1(r)
&=-
2\ell\sigma
\left(
r^2A+fB
\right),
\label{eq:radial_A1}
\\
\mathcal{A}_0(r)
&=
\ell^2
\left(
r^2A^2\sigma^2-f
\right)
-fr^2\mu^2
\left(
1-\sigma^2G
\right)^2.
\label{eq:radial_A0}
\end{align}
These coefficients contain the effects of both the spin--curvature
interaction and the scalar-dependent effective mass.

At a turning point, Eq.~\eqref{eq:radial_quadratic_energy} gives the
algebraic equation
\begin{align}
\mathcal{A}_2e^2
+
\mathcal{A}_1e
+
\mathcal{A}_0
=
0.
\label{eq:energy_quadratic_equation}
\end{align}
Its two roots define the two branches of the effective potential,
\begin{align}
e=V_{\rm eff}^{\pm}(r;\ell,s,g_s).
\label{eq:effective_potential_definition}
\end{align}
Equivalently, the radial function can be factorized as
\begin{align}
\mathcal{R}(r)
=
\mathcal{A}_2(r)
\left[
e-V_{\rm eff}^{+}(r)
\right]
\left[
e-V_{\rm eff}^{-}(r)
\right].
\label{eq:radial_function_factorized}
\end{align}

Formally, the two branches are obtained from the quadratic formula,
\begin{align}
V_{\rm eff}^{\pm}
=
\frac{
-\mathcal{A}_1
\pm
\sqrt{
\mathcal{A}_1^2
-
4\mathcal{A}_2\mathcal{A}_0
}
}{
2\mathcal{A}_2
},
\label{eq:effective_potential_formal}
\end{align}
with the requirements
\begin{align}
\mathcal{A}_2\neq0,
\qquad
\mathcal{A}_1^2-4\mathcal{A}_2\mathcal{A}_0\geq0.
\label{eq:effective_potential_reality}
\end{align}
After inserting the explicit BBMB functions, the fully expanded
expression for $V_{\rm eff}^{\pm}$ becomes lengthy and does not
provide additional physical insight. We therefore do not display it
explicitly and instead evaluate the potential using the compact
algebraic form given by
Eqs.~\eqref{eq:radial_A2}--\eqref{eq:effective_potential_formal}.

The positive-energy branch relevant to the physical particle motion
will be denoted simply by
\begin{align}
V_{\rm eff}(r)
\equiv
V_{\rm eff}^{+}(r).
\label{eq:physical_effective_potential}
\end{align}
As a consistency check, in the joint limit
\begin{align}
s\rightarrow0,
\qquad
g_s\rightarrow0,
\end{align}
one has
\begin{align}
\sigma\rightarrow0,
\qquad
\mu\rightarrow1,
\qquad
\mathcal{D}\rightarrow1,
\end{align}
and the radial function reduces to
\begin{align}
\mathcal{R}(r)
=
r^2e^2
-
f(r)\left[\ell^2+r^2\right].
\label{eq:radial_spinless_limit}
\end{align}
The corresponding positive-energy branch becomes
\begin{align}
V_{\rm eff}(r)
=
\sqrt{
f(r)
\left(
1+\frac{\ell^2}{r^2}
\right)
},
\label{eq:effective_potential_spinless_limit}
\end{align}
which is the standard effective potential for a massive spinless
particle in the BBMB geometry.

\section{Effective potential and circular motion}\label{Sec4}
 
We now investigate the circular motion of a scalar-coupled spinning particle using the positive-energy branch of the effective potential,
\begin{align}
V_{\rm eff}(r)\equiv V_{\rm eff}^{+}(r).
\label{eq:positive_effective_potential}
\end{align}
Throughout the numerical analysis, we set
\begin{align}
M=1,
\qquad
\kappa=1,
\label{eq:numerical_units}
\end{align}
and retain only solutions satisfying
\begin{align}
r>1,
\qquad
m_*>0,
\qquad
\mathcal{D}(r)\neq0,
\label{eq:physical_domain_results}
\end{align}
together with the requirement that $V_{\rm eff}$ remain real.
The spin parameter $s$ is defined such that $s>0$ corresponds to a spin
antiparallel to the orbital angular momentum (anti-aligned), while $s<0$
corresponds to the aligned configuration. The coupling $g_s$ quoted in
the figures of this section is the coupling constant before the
redefinition of Sec.~IV.C; for $\kappa=1$ the coupling that enters the
effective mass is $\tilde g_s=\sqrt{6}\,g_s$.
 
A circular orbit at $r=r_c$ satisfies
\begin{align}
e_c=V_{\rm eff}(r_c),
\qquad
\left.
\frac{dV_{\rm eff}}{dr}
\right|_{r=r_c}=0.
\label{eq:circular_orbit_conditions}
\end{align}
The stability of the orbit is determined by the second derivative of
the effective potential. A stable circular orbit corresponds to
\begin{align}
\left.
\frac{d^2V_{\rm eff}}{dr^2}
\right|_{r=r_c}>0,
\label{eq:stable_orbit_condition}
\end{align}
whereas an unstable circular orbit satisfies
\begin{align}
\left.
\frac{d^2V_{\rm eff}}{dr^2}
\right|_{r=r_c}<0.
\label{eq:unstable_orbit_condition}
\end{align}
Thus, the local minima and maxima of the effective potential represent
stable and unstable circular orbits, respectively.
 
The marginally stable circular orbit is determined by
\begin{align}
e_{\rm ms}=V_{\rm eff}(r_{\rm ms}),
\qquad
V_{\rm eff}'(r_{\rm ms})=0,
\qquad
V_{\rm eff}''(r_{\rm ms})=0.
\label{eq:marginal_orbit_conditions}
\end{align}
The innermost physical solution of these equations defines the ISCO.
Accordingly, the quantities
$r_{\rm ISCO}$, $e_{\rm ISCO}$, $\ell_{\rm ISCO}$ are obtained by solving
\begin{align}
\begin{split}
e_{\rm ISCO}&=V_{\rm eff}(r_{\rm ISCO}),\\
V_{\rm eff}'(r_{\rm ISCO})&=0,
\qquad V_{\rm eff}''(r_{\rm ISCO})=0
\end{split}
\label{eq:ISCO_conditions}
\end{align}
for fixed values of $s$ and $g_s$.
 
\begin{figure}[!ht]
\centering
\includegraphics[width=0.48\textwidth]{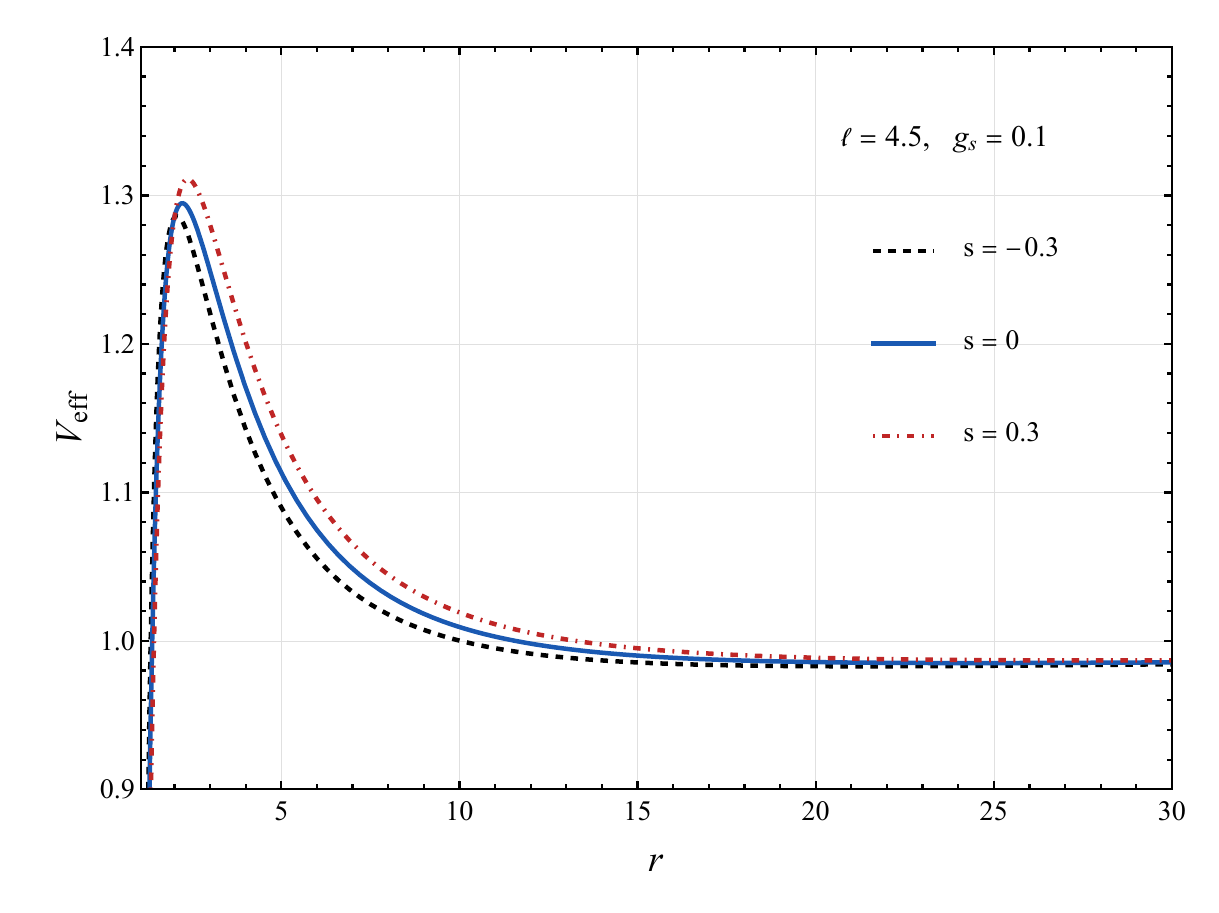}
\hfill
\includegraphics[width=0.48\textwidth]{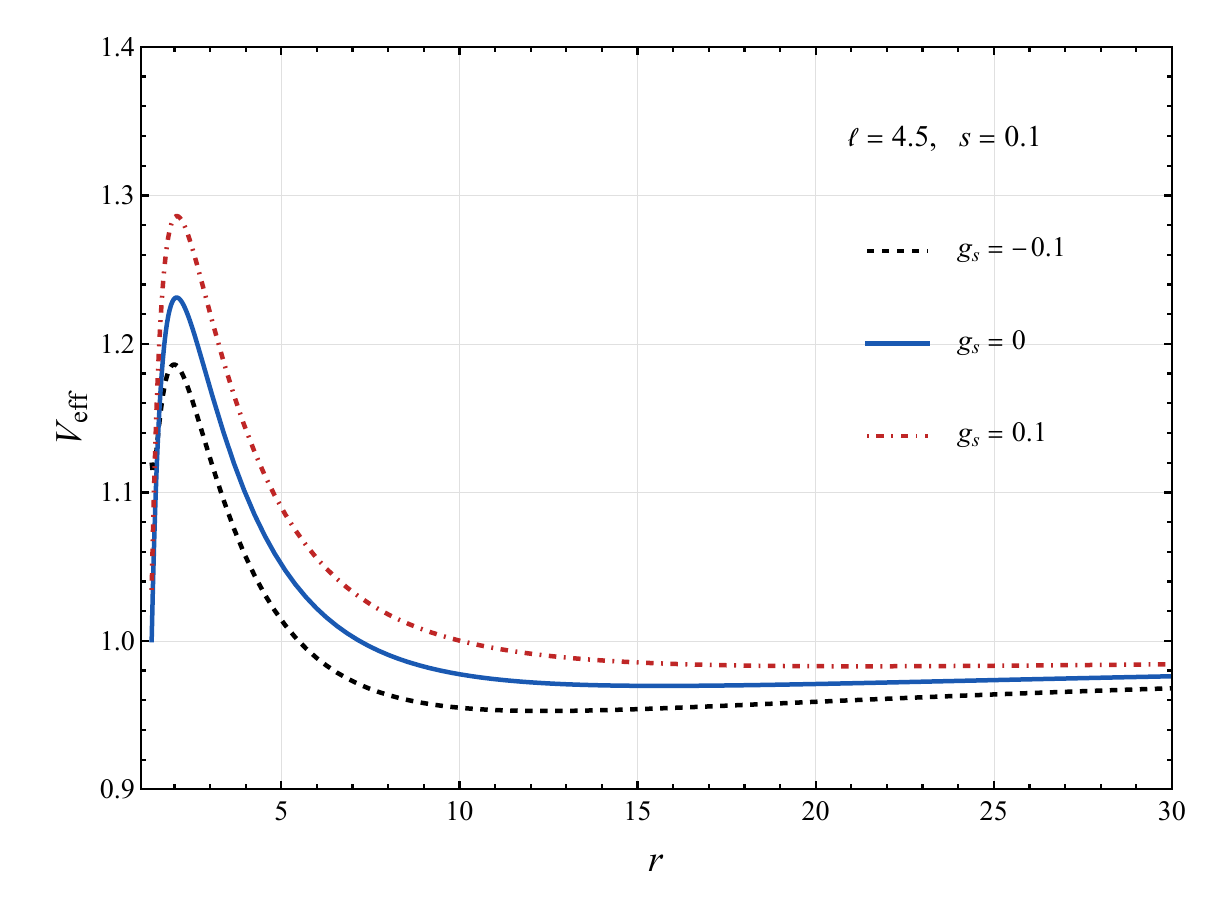}
\caption{Effective potential $V_{\rm eff}$ as a function of the radial
coordinate. The upper panel shows the dependence on the particle spin
for $\ell=4.5$ and $g_s=0.1$, with $s=-0.3$, $0$, and $0.3$. The
lower panel shows the dependence on the scalar-coupling parameter for
$\ell=4.5$ and $s=0.1$, with $g_s=-0.1$, $0$, and $0.1$. All
quantities are given in units of $M=1$ and $\kappa=1$.}
\label{fig:effective_potential_profiles}
\end{figure}

Figure~\ref{fig:effective_potential_profiles} shows the influence of
the spin and scalar-coupling parameters on the effective potential.
In the upper panel, the specific angular momentum and scalar coupling
are fixed at
\begin{align}
\ell=4.5,
\qquad
g_s=0.1,
\end{align}
while the spin parameter takes the values $s=-0.3$, $0$, and $0.3$.
Increasing $s$ raises the local maximum of the effective potential.
Therefore, for the parameter range considered, positive (anti-aligned)
spin produces a higher potential barrier, whereas negative (aligned)
spin lowers it. The difference between the curves is most pronounced in
the strong-field region and gradually decreases with increasing radial
distance.
 
In the lower panel, the specific angular momentum and spin are fixed
at
\begin{align}
\ell=4.5,
\qquad
s=0.1,
\end{align}
while the scalar-coupling parameter takes the values $g_s=-0.1$, $0$,
and $0.1$. Increasing $g_s$ raises the local maximum and shifts the
outer part of the effective potential upward. By contrast, negative
scalar coupling lowers the potential barrier and produces a deeper
minimum at intermediate radii.
 
The influence of $g_s$ enters through both the effective mass and the effective specific spin. Consequently, changing $g_s$ modifies both the direct interaction with the scalar field and the effective strength of the spin--curvature coupling.
 
For $g_s=-0.1$, i.e.\ $\tilde g_s=-\sqrt{6}\,(0.1)\simeq-0.245$, the
effective mass vanishes at $r_* =M(1-\tilde g_s)\simeq1.245M$. The
corresponding curve is therefore considered only in the physical
region $r>r_*$, where $m_*>0$.
 
In both panels, the differences between the curves decrease as the
radial coordinate increases. At spatial infinity, the scalar field
vanishes and the effective potential approaches
\begin{align}
V_{\rm eff}(r)\longrightarrow1.
\label{eq:Veff_asymptotic}
\end{align}
The effects of the particle spin and scalar coupling are therefore
mainly significant in the strong-field region around the black hole.
 
We next examine the specific angular momentum and energy associated
with circular motion. For fixed values of the particle spin $s$ and
the scalar-coupling parameter $g_s$, the circular-orbit quantities are
determined from
\begin{align}
\left.
\frac{\partial V_{\rm eff}(r;\ell,s,g_s)}
{\partial r}
\right|_{\ell=\ell_c(r)}
=0,
\qquad
e_c(r)
=
V_{\rm eff}\bigl(r;\ell_c(r),s,g_s\bigr).
\label{eq:circular_energy_angular_momentum}
\end{align}
The functions $\ell_c(r)$ and $e_c(r)$ therefore represent the
specific angular momentum and energy required to maintain a circular
configuration at a prescribed radial coordinate. These curves contain
both stable and unstable circular branches; their stability must still
be determined independently from the sign of
$V_{\rm eff}''(r)$. Differentiating the first condition in
Eq.~(\ref{eq:circular_energy_angular_momentum}) with respect to $r$, and
using it in the derivative of $e_c(r)$, gives
\begin{align}
V_{\rm eff}''(r)
=
-\frac{\partial^2V_{\rm eff}}{\partial\ell\,\partial r}\,\ell_c'(r),
\qquad
e_c'(r)
=
\frac{\partial V_{\rm eff}}{\partial\ell}\,\ell_c'(r),
\label{eq:Vpp_lc_prime}
\end{align}
so that $V_{\rm eff}''=0$, $\ell_c'=0$ and $e_c'=0$ hold at the same
radius. Hence the extrema of $\ell_c(r)$ and $e_c(r)$ coincide with the
marginally stable orbit.
 
\begin{figure}[!ht]
\centering
\includegraphics[width=0.48\textwidth]{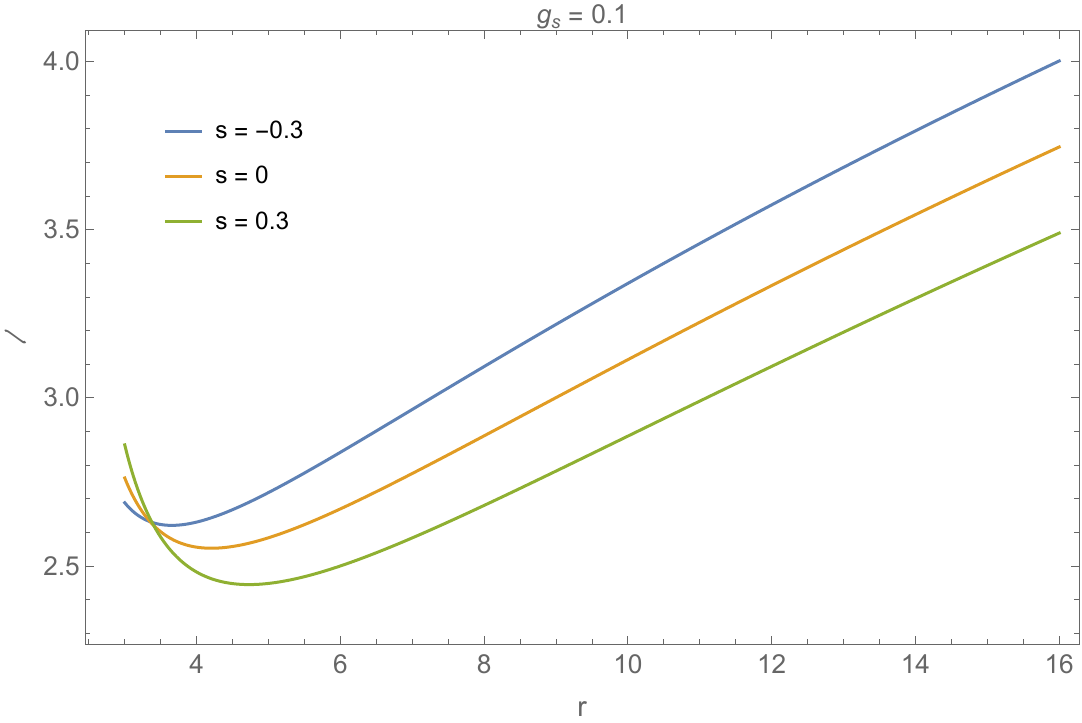}
\hfill
\includegraphics[width=0.48\textwidth]{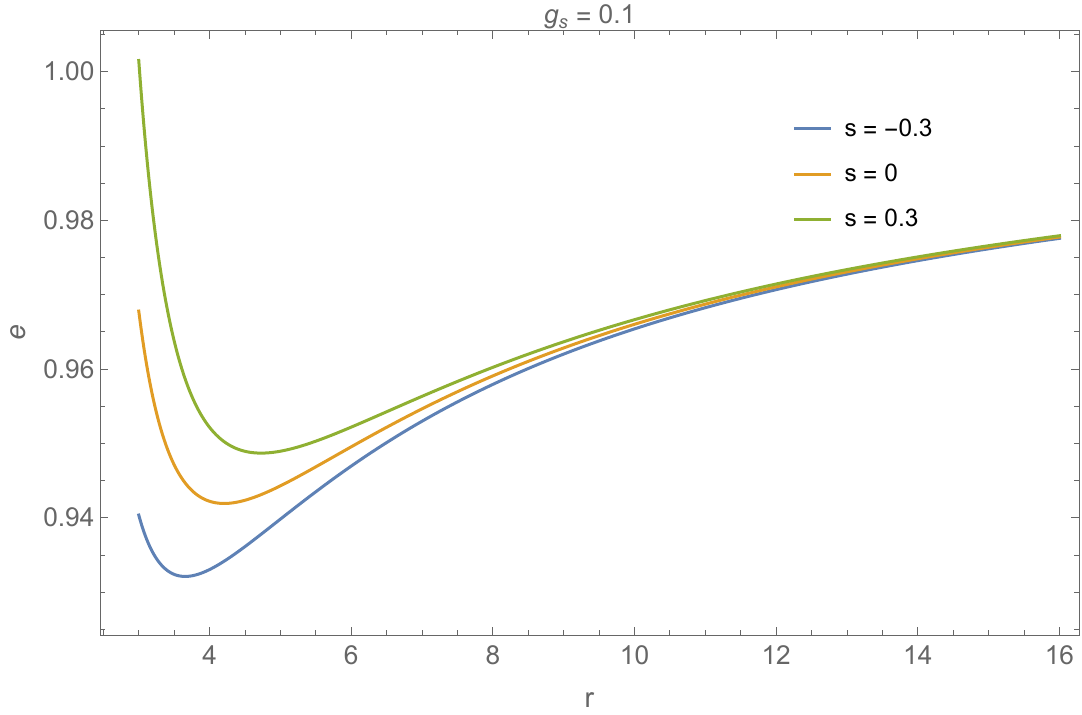}
\caption{Specific angular momentum $\ell_c$ (upper panel) and specific
energy $e_c$ (lower panel) of circular configurations as functions of
the radial coordinate for fixed $g_s=0.1$. The curves correspond to
$s=-0.3$, $0$, and $0.3$. Increasing the particle spin lowers the
angular momentum required for circular motion, while raising the
corresponding circular-orbit energy.}
\label{fig:circular_spin}
\end{figure}

Figure~\ref{fig:circular_spin} shows the influence of the particle
spin on the circular-orbit parameters for fixed $g_s=0.1$. The upper
panel displays $\ell_c(r)$ for $s=-0.3$, $0$, and $0.3$. At a given
radius, increasing the spin parameter systematically reduces the
specific angular momentum required for circular motion. Within our
sign convention, positive $s$ corresponds to the anti-aligned-spin
configuration. For anti-aligned spin the spin--curvature interaction
therefore reduces the orbital angular momentum needed to balance the
radial interaction, whereas for negative (aligned) spin the
spin--curvature contribution acts in the opposite direction and a
larger value of $\ell_c$ is required.
 
Each angular-momentum curve possesses a minimum. Increasing $s$ lowers
this minimum and shifts it toward a larger radial coordinate. This
behavior shows that the spin interaction changes not only the amount
of angular momentum required at a fixed radius, but also the structure
of the circular-orbit branch itself. By Eq.~(\ref{eq:Vpp_lc_prime}),
the minimum of $\ell_c(r)$ is the marginally stable orbit,
$V_{\rm eff}''(r)=0$, so that the outward shift of the minimum with
increasing $s$ is the outward shift of the ISCO.
 
The lower panel of Fig.~\ref{fig:circular_spin} presents the
corresponding specific energy $e_c(r)$. In contrast to the behavior of
the angular momentum, increasing $s$ raises the circular-orbit energy
throughout the strong-field region. Thus, although positive
(anti-aligned) spin reduces the orbital angular momentum required for
circular motion, it also makes the corresponding orbit less strongly
bound. Negative (aligned) spin, on the other hand, produces lower
values of $e_c$ and therefore more strongly bound circular
configurations within the parameter range considered.
 
The minima of the energy curves also move outward as $s$ increases.
The simultaneous outward displacement of the minima of $\ell_c(r)$
and $e_c(r)$ shows that positive spin shifts the characteristic
strong-field circular-orbit structure away from the black-hole
horizon. At large radial distances, the spin-dependent energy curves
gradually approach one another and tend toward
\begin{align}
e_c(r)\longrightarrow1,
\qquad r\longrightarrow\infty,
\end{align}
as expected for a massive particle approaching rest energy in an
asymptotically flat region.
 
\begin{figure}[!ht]
\centering
\includegraphics[width=0.48\textwidth]{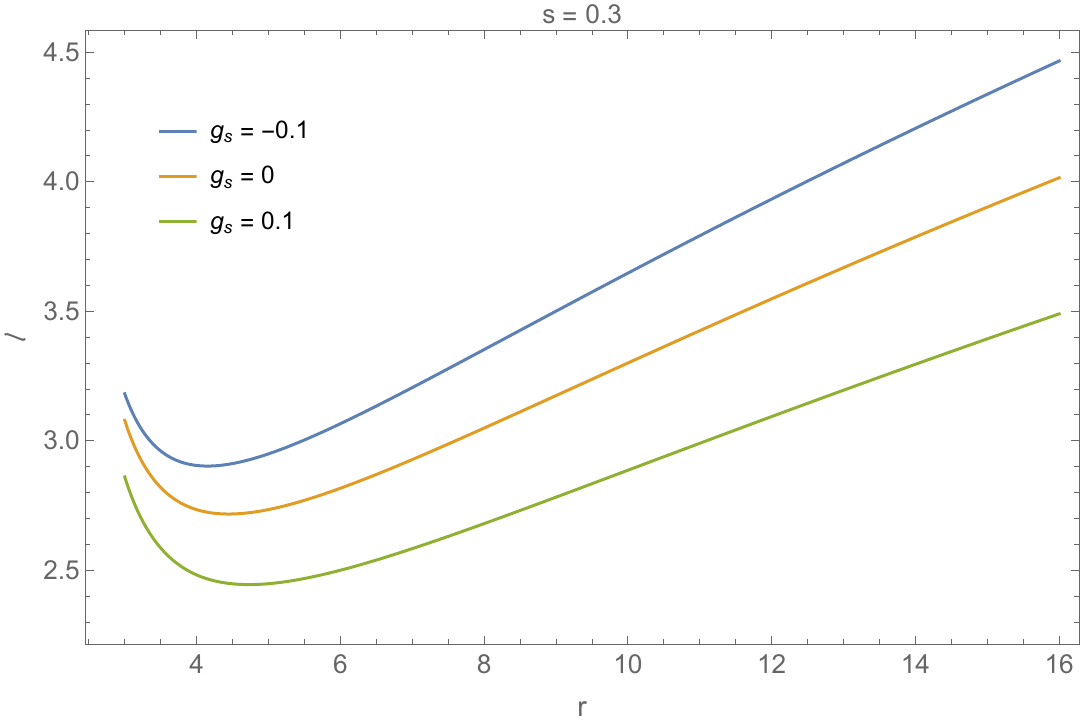}
\hfill
\includegraphics[width=0.48\textwidth]{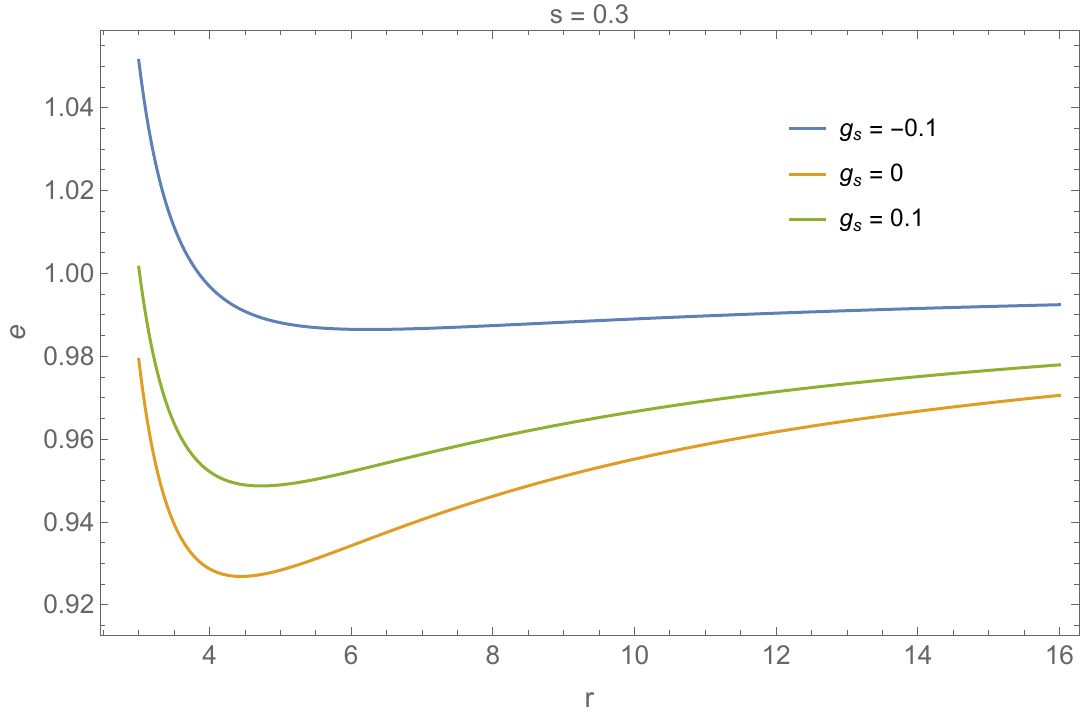}
\caption{Specific angular momentum $\ell_c$ (upper panel) and specific
energy $e_c$ (lower panel) of circular configurations as functions of
the radial coordinate for fixed $s=0.3$. The curves correspond to
$g_s=-0.1$, $0$, and $0.1$. Increasing $g_s$ lowers the angular
momentum required for circular motion, while the circular-orbit energy
shows a nonmonotonic dependence on the scalar coupling.}
\label{fig:circular_scalar}
\end{figure}

The influence of the scalar coupling is shown in
Fig.~\ref{fig:circular_scalar}, where the spin is fixed at $s=0.3$
and the curves correspond to $g_s=-0.1$, $0$, and $0.1$. The upper
panel demonstrates that increasing $g_s$ lowers $\ell_c(r)$ over the
entire radial interval displayed. Circular configurations with
negative scalar coupling require the largest angular momentum, whereas
positive scalar coupling leads to the smallest value of $\ell_c$ at a
given radius. The minimum of the angular-momentum curve also moves
outward as $g_s$ increases.
 
This behavior cannot be interpreted as the action of a single additional radial force because the scalar coupling enters the particle dynamics in two distinct ways. It changes the effective mass and simultaneously modifies the effective specific spin. Consequently, varying $g_s$ changes both the direct scalar interaction and the strength of the spin--curvature coupling. The monotonic ordering of the angular-momentum curves is therefore the net result of these two effects rather than a purely scalar or purely spin-induced contribution.
 
The scalar-coupling dependence of the circular-orbit energy, shown in
the lower panel of Fig.~\ref{fig:circular_scalar}, is more intricate.
The energy is not ordered monotonically with $g_s$. The minimally
coupled case $g_s=0$ gives the lowest energy over most of the displayed
region, while the positive-coupling curve lies above it and the
negative-coupling curve gives the largest energy.
 
This nonmonotonic behavior reflects the competition between the
effective-mass contribution and the modified spin interaction. For
positive $g_s$, the effective mass satisfies $m_*>m$, which tends
to increase the energy associated with the circular configuration,
while the effective spin $\sigma=s/\mu$ is reduced. For negative
$g_s$, the effective mass is smaller, but the effective spin is
enhanced. For the anti-aligned spin $s=0.3$ considered here, the
resulting amplification of the spin--curvature interaction is
particularly important in the strong-field region and can dominate the
direct reduction of the effective mass. This competition explains why
the negative-coupling branch can possess a larger circular-orbit energy
than both the minimally coupled and positive-coupling cases.
 
For the negative-coupling branch, the effective mass vanishes at
\begin{align}
r_*
=
M(1-\tilde g_s).
\end{align}
For $g_s=-0.1$ ($\tilde g_s\simeq-0.245$), this gives
$r_*\simeq1.245M$, and only the region
$r>r_*$ is physically admissible. Although the plotted interval lies
outside this boundary, the proximity of the effective-mass singular
structure enhances the sensitivity of the inner circular orbits to
negative scalar coupling.
 
Some of the inner circular configurations satisfy $e_c>1$. Such
solutions obey the algebraic circularity conditions but are
energetically unbound relative to a particle at rest at spatial
infinity. They should therefore be distinguished from bound circular
orbits with $e_c<1$.
 
The circular-orbit curves provide the basis for determining the
innermost stable circular orbit. By Eq.~(\ref{eq:Vpp_lc_prime}), the
ISCO is located at the common minimum of $\ell_c(r)$ and $e_c(r)$, and
equivalently is obtained by imposing
\begin{align}
\begin{split}
e_{\rm ISCO}&=V_{\rm eff}(r_{\rm ISCO}),\\
V_{\rm eff}'(r_{\rm ISCO})&=0,
\qquad V_{\rm eff}''(r_{\rm ISCO})=0.
\end{split}
\label{eq:ISCO_after_circular_curves}
\end{align}
The dependence of $r_{\rm ISCO}$, $\ell_{\rm ISCO}$, and
$e_{\rm ISCO}$ on $s$ and $g_s$ is analyzed in the following part.
 
\begin{figure}[!ht]
\centering
\includegraphics[width=0.48\textwidth]{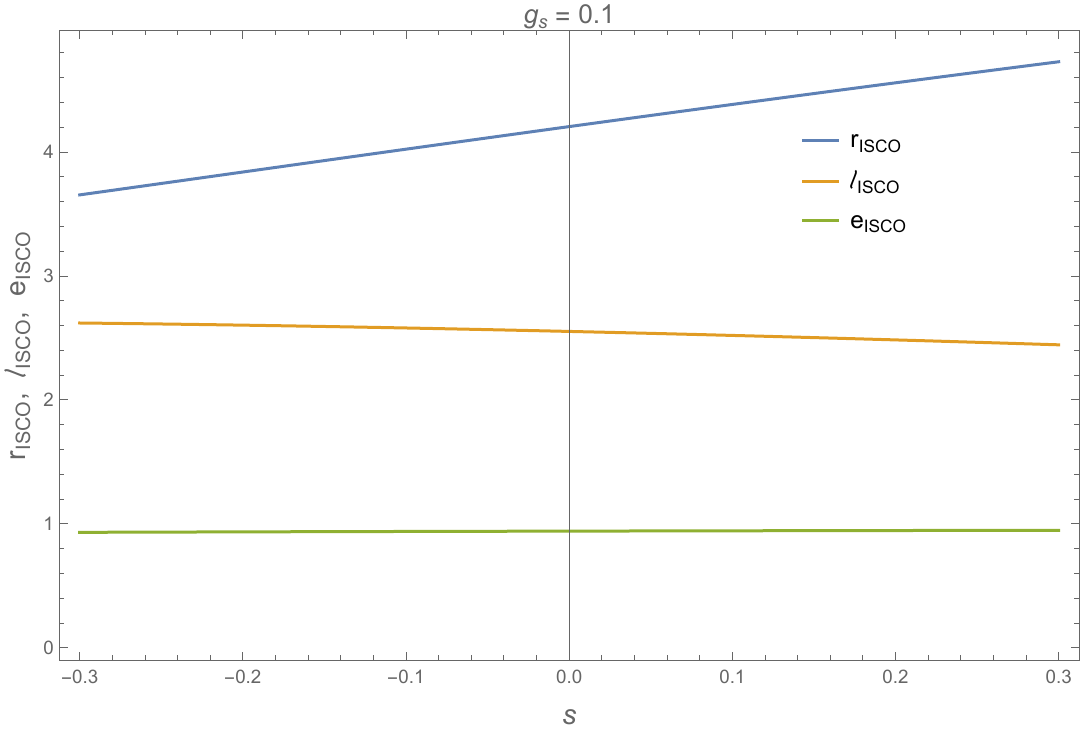}
\hfill
\includegraphics[width=0.48\textwidth]{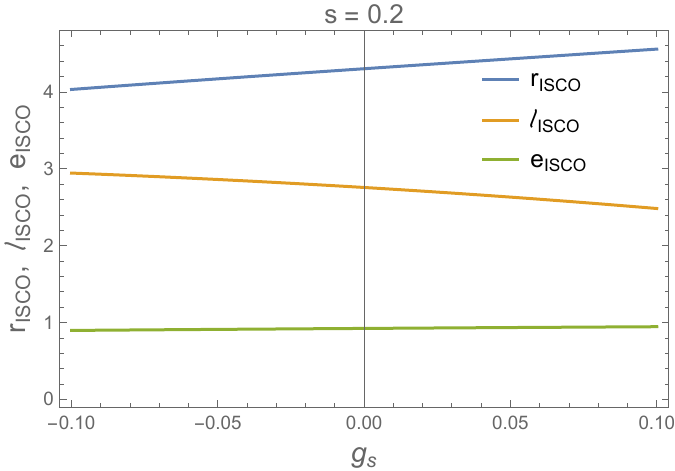}
\caption{ISCO radius $r_{\rm ISCO}$, specific angular momentum
$\ell_{\rm ISCO}$, and specific energy $e_{\rm ISCO}$. The upper panel
shows their dependence on the particle spin $s$ for fixed $g_s=0.1$.
The lower panel shows their dependence on the scalar-coupling
parameter $g_s$ for fixed $s=0.2$. In both cases, increasing the
varied parameter shifts the ISCO outward, decreases
$\ell_{\rm ISCO}$, and increases $e_{\rm ISCO}$.}
\label{fig:ISCO_parameters}
\end{figure}

Using the marginal-stability conditions introduced above, we determine
$r_{\rm ISCO}$, $\ell_{\rm ISCO}$, and $e_{\rm ISCO}$ numerically.
Their dependence on the particle spin and scalar-coupling parameter is
shown in Fig.~\ref{fig:ISCO_parameters}.
 
For fixed $g_s=0.1$, the upper panel shows that the ISCO radius
increases continuously as the spin parameter is varied from negative
to positive values. Hence, within the adopted sign convention, the
anti-aligned-spin configuration shifts the onset of radial instability
away from the black hole, whereas the aligned configuration permits
stable circular motion at smaller radii.
 
At the same time, $\ell_{\rm ISCO}$ decreases as $s$ increases. This
does not contradict the outward displacement of the ISCO. Increasing
$s$ lowers the whole curve $\ell_c(r)$ and shifts its minimum, which is
the ISCO, toward larger radii, so that $\ell_{\rm ISCO}$, the value of
$\ell_c$ at this minimum, decreases while $r_{\rm ISCO}$ increases.
 
The ISCO energy exhibits a weaker but increasing dependence on $s$.
The positive-spin configurations consequently possess slightly larger
values of $e_{\rm ISCO}$ and are therefore less strongly bound than
the negative-spin configurations. Nevertheless, the entire displayed
branch satisfies $e_{\rm ISCO}<1$, so the corresponding marginally
stable configurations remain energetically bound relative to a
particle at rest at spatial infinity.
 
The lower panel of Fig.~\ref{fig:ISCO_parameters} presents the
dependence on $g_s$ for fixed $s=0.2$. Increasing the scalar coupling
again shifts the ISCO outward and lowers its specific angular
momentum. The similarity between this behavior and the spin dependence indicates that both parameters modify the strong-field circular-orbit structure in the same qualitative manner: increasing either $s$ or $g_s$ shifts the ISCO to a larger radius while reducing the corresponding specific angular momentum.
 
The corresponding energy increases with $g_s$, showing that the
outward displacement is accompanied by a reduction in the binding
energy. The variation of $e_{\rm ISCO}$ with the scalar coupling is
more pronounced than its variation with the spin over the parameter
intervals displayed. The scalar interaction therefore has a
particularly visible influence on the energetic properties of the
marginally stable orbit, whereas the spin variation produces a
stronger relative change in its radial position.
 
It is also useful to distinguish the trends of the ISCO quantities
from those of generic circular configurations at a fixed radius. The
ISCO is the common extremum of $\ell_c(r)$ and $e_c(r)$,
Eq.~(\ref{eq:Vpp_lc_prime}), so the curves in
Fig.~\ref{fig:ISCO_parameters} follow the positions and values of these
minima, and therefore identify the actual point at which the stable and
unstable circular branches meet.
 
Overall, the numerical results reveal a correlated modification of
the marginally stable orbit. Increasing either $s$ or $g_s$ moves the
stability boundary to a larger radius while reducing the orbital
angular momentum needed at that boundary. The accompanying increase
in $e_{\rm ISCO}$ indicates that the shifted configurations become
less tightly bound.

\section{Momentum--velocity relation and causal constraint}
\label{Sec5}

For a spinning particle, the four-momentum $p^\mu$ is not generally
parallel to the tangent vector $u^\mu$. Therefore, the momentum
components obtained from the conserved quantities and the mass-shell
condition do not directly determine the particle trajectory. The
relation between $p^\mu$ and $u^\mu$ follows by differentiating the
Tulczyjew--Dixon condition along the worldline and using the equations
of motion. This gives
\begin{align}
\left[
\mu^2\delta^\mu{}_\rho
-\frac{1}{2}
S^{\mu\nu}
R_{\nu\rho\alpha\beta}
S^{\alpha\beta}
\right]u^\rho
=
\mu p^\mu
+
S^{\mu\nu}\nabla_\nu\mu .
\label{eq:momentum_velocity_relation}
\end{align}

Introducing
\begin{align}
K^\mu{}_\rho
&=
\mu^2\delta^\mu{}_\rho
-\frac{1}{2}
S^{\mu\nu}
R_{\nu\rho\alpha\beta}
S^{\alpha\beta},
\nonumber\\
W^\mu
&=
\mu p^\mu+S^{\mu\nu}\nabla_\nu\mu ,
\label{eq:KW_definitions}
\end{align}
the momentum--velocity relation takes the compact form
\begin{align}
K^\mu{}_\rho u^\rho=W^\mu .
\label{eq:compact_momentum_velocity}
\end{align}

Since $\mu$ depends only on the radial coordinate,
\begin{align}
\nabla_\nu\mu=\mu'(r)\delta^r{}_\nu .
\label{eq:radial_mu_gradient}
\end{align}
For equatorial motion with the spin perpendicular to the orbital
plane, the complete algebraic system is therefore
\begin{align}
\left(
\begin{array}{cccc}
K^t{}_t      & K^t{}_r      & 0       & K^t{}_\phi      \\[1mm]
K^r{}_t      & K^r{}_r      & 0       & K^r{}_\phi      \\[1mm]
0            & 0            & \mu^2   & 0                \\[1mm]
K^\phi{}_t   & K^\phi{}_r   & 0       & K^\phi{}_\phi
\end{array}
\right)
\left(
\begin{array}{c}
u^t\\[1mm]
u^r\\[1mm]
u^\theta\\[1mm]
u^\phi
\end{array}
\right)
=
\left(
\begin{array}{c}
\mu p^t+S^{tr}\mu'\\[1mm]
\mu p^r\\[1mm]
0\\[1mm]
\mu p^\phi-S^{r\phi}\mu'
\end{array}
\right).
\label{eq:full_velocity_matrix}
\end{align}
The polar equation immediately gives $u^\theta=0$, consistently with
the restriction to the equatorial plane. The remaining components
$u^t$, $u^r$, and $u^\phi$ are coupled through the spin--curvature
terms contained in $K^\mu{}_\rho$.

Provided that the coefficient matrix is nonsingular, the tangent
vector is obtained algebraically as
\begin{align}
u^\mu
=
\left(K^{-1}\right)^\mu{}_\nu W^\nu .
\label{eq:velocity_inverse_solution}
\end{align}
Thus, once the position and momentum are known, the velocity
components can be reconstructed without introducing a separate
differential equation for $u^\mu$. The inversion is well defined only
when
\begin{align}
\det K\neq0.
\label{eq:velocity_matrix_condition}
\end{align}
A zero of $\det K$ corresponds to a singular momentum--velocity map
and lies outside the regular domain of the present description.

The orbital equations can then be expressed through ratios of the
velocity components,
\begin{align}
\frac{dr}{dt}=\frac{u^r}{u^t},
\qquad
\frac{d\phi}{dt}=\frac{u^\phi}{u^t},
\qquad
\frac{dr}{d\phi}=\frac{u^r}{u^\phi}.
\label{eq:trajectory_velocity_ratios}
\end{align}

These relations determine the coordinate trajectory once the algebraic system~\eqref{eq:full_velocity_matrix} has been solved. In the present case, the inversion of the momentum--velocity relation can be carried out explicitly, yielding the nonvanishing components of the particle's tangent vector in terms of the radial coordinate and the dynamical variables. In particular, we obtain
\begin{align}
u^t &=
-\frac{r^2}{f\mathcal{M}}
\left(
2p_t r\mu^3
-p_t s^2\mu f'
-2p_\phi s f\mu'
\right),
\label{eq181}
\end{align}

\begin{align}
u^r &=
- \epsilon \frac{r\sqrt{p_t^2r^2-f(p_\phi^2+r^2\mu^2)}}
{\mathcal{M}}
\left(
2r\mu^3-s^2\mu f'
\right),
\label{eq182}
\end{align}

\begin{align}
u^\phi &=
\frac{r}{\mathcal{M}}
\left(
2p_\phi\mu^3
-2p_t r s\mu'
-p_\phi s^2\mu f''
\right),
\label{eq183}
\end{align}

where the $\epsilon=\pm1$ and the common denominator $\mathcal{M}$ is defined as:
\begin{align}
    \mathcal{M}=2r^3 \mu^4-r^2s^2\mu^2f'+p_\phi^2 s^2(rf''-f')
\end{align}

These expressions provide the direct link between the momentum variables obtained from the conserved quantities and the actual tangent vector governing the particle trajectory. As a consistency check, in the spinless limit $s\rightarrow0$, the common denominator reduces to $\mathcal{M}=2r^3\mu^4$, and Eqs.~\eqref{eq181}--\eqref{eq183} recover the standard relation between the four-momentum and the tangent vector, $u^\mu=p^\mu/\mu$. Thus, the terms proportional to $s$ and $s^2$ represent the corrections to the momentum--velocity relation induced by the spin--curvature coupling.

\subsection{Numerical trajectories}
\label{sec:numerical_trajectories}

The explicit momentum--velocity relations obtained above provide the
first-order system required for the numerical reconstruction of the
particle trajectory. Introducing an affine parameter $\lambda$ along
the worldline, the coordinate evolution is governed by
\begin{align}
\frac{dt}{d\lambda}=u^t,\qquad
\frac{dr}{d\lambda}=u^r,\qquad
\frac{d\phi}{d\lambda}=u^\phi ,
\label{eq:coordinate_evolution}
\end{align}
where the velocity components on the right-hand side are given by
Eqs.~\eqref{eq181}--\eqref{eq183}, with $p_t$ and $p_\phi$ taken from
Eqs.~\eqref{eq109}--\eqref{eq111}. Thus, once the conserved quantities
$e$ and $\ell$ and the spin parameter $s$ are specified, the particle
trajectory is obtained by direct numerical integration with respect to
$\lambda$. The particle is released at $r_0$ with $\phi_0=0$ and an
ingoing radial velocity, and the sign of $u^r$ is reversed whenever the
orbit reaches a turning point, $\mathcal{R}(r)=0$. The integration is
stopped when the particle reaches the boundary of the validity domain,
that is, $r_\ast=M(1- g_s)$ for $ g_s<0$, or where
$\mathcal{M}\to0$ or $\mathcal{D}\to0$.

For equatorial motion, the resulting orbit can be represented in the
Cartesian plane through
\begin{align}
x(\lambda)=r(\lambda)\cos\phi(\lambda),
\qquad
y(\lambda)=r(\lambda)\sin\phi(\lambda).
\label{eq:cartesian_trajectory}
\end{align}
This representation allows the effects of the spin--curvature
coupling on the orbital trajectory to be visualized directly.

\begin{figure}[!ht]
\centering
\includegraphics[width=0.48\textwidth]{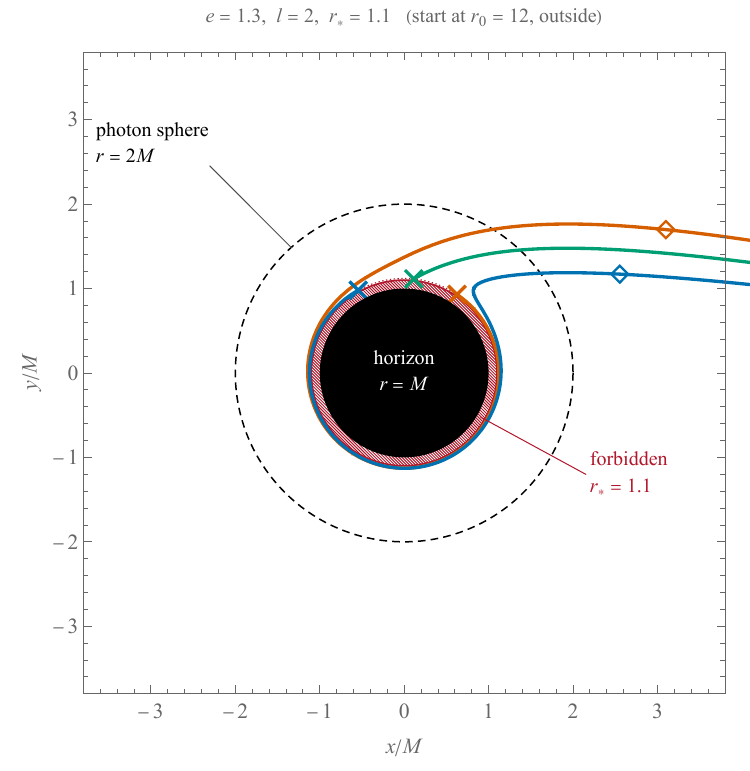}
\hfill
\includegraphics[width=0.48\textwidth]{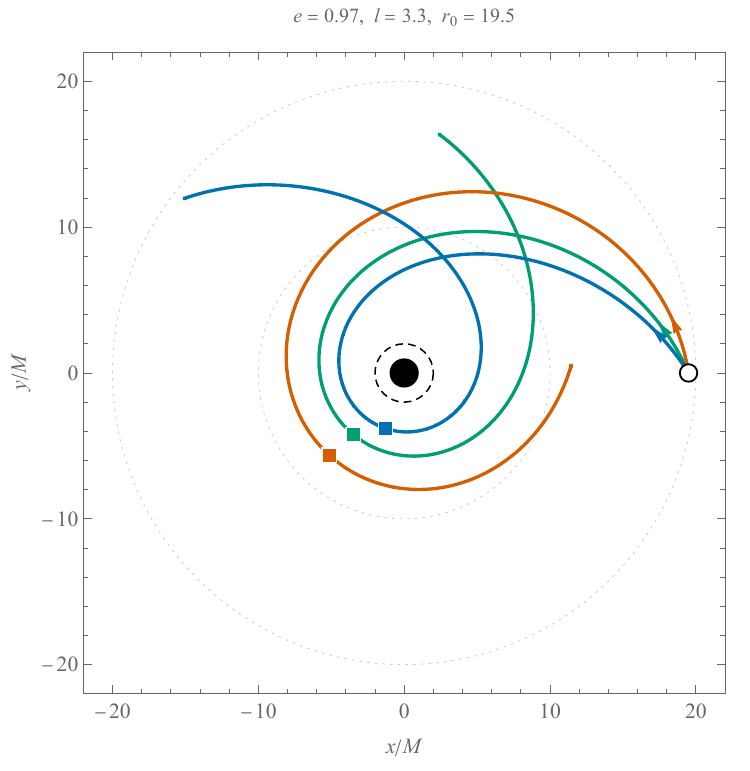}
\caption{Equatorial trajectories for $s=-0.3$ (blue, aligned), $s=0$
(green) and $s=+0.3$ (orange, anti-aligned), starting from the same
point. The black disk is the horizon ($r=M$) and the dashed circle is
the photon sphere ($r=2M$). Upper panel: plunging motion for
$\tilde g_s=-0.1$, $e=1.3$, $\ell=2$, $r_0=12M$. The hatched ring is
the forbidden region $M<r\le r_\ast=1.1M$, and the crosses mark where
the integration stops at $r_\ast$. Lower panel: bound motion for
$\tilde g_s=0.1$, $e=0.97$, $\ell=3.3$, $r_0=19.5M$.}
\label{fig5}
\end{figure}

Figure~\ref{fig5} illustrates the effect of the spin orientation on
the particle trajectory. The three particles in each panel have the
same $e$, $\ell$, $g_s$ and starting point and differ only in
the spin parameter, so every difference between the curves is caused by
the spin.

In the lower panel the motion is bound. The aligned particle
($s=-0.3$) penetrates deepest, with a closest approach
$r_{\rm min}\simeq4.0M$. The spinless particle comes only to
$r_{\rm min}\simeq5.5M$, and the anti-aligned particle ($s=+0.3$) stays
farthest out, with $r_{\rm min}\simeq7.6M$. The outer turning points
move in the opposite sense, at $r\simeq24.0M$, $22.3M$ and $20.0M$,
respectively, so the aligned orbit is both deeper and more eccentric.
This is the orbital counterpart of the lower potential barrier for
aligned spin seen in Fig.~\ref{fig:effective_potential_profiles}.

In the upper panel the energy $e=1.3$ exceeds the barrier for all
three spins. The radicand of $u^r$ stays positive down to $r_\ast$, so
there is no turning point and the particles plunge. The integration is
stopped at $r_\ast=1.1M$ (crosses), where $m_*\to0$ and the effective
spin $\sigma=s/\mu$ diverges, so that the model breaks down. The three
particles reach $r_\ast$ at different azimuthal angles, showing that the
spin changes the deflection accumulated during the infall.

Reversing the sign of $s$ at fixed magnitude therefore changes both the
radial evolution and the azimuthal deflection of the particle. This
asymmetry originates from the terms linear in $s$ in the momenta,
Eqs.~\eqref{eq109}--\eqref{eq111}, and in the reconstructed
momentum--velocity relation, demonstrating that the orientation of the
particle spin, rather than merely its magnitude, directly affects the
orbital dynamics.

\subsection{Causal constraint}
\label{sec:causal_isco}

The momentum--velocity relation does not by itself guarantee that the
reconstructed tangent vector is timelike, so we examine its norm,
\begin{align}
\mathcal{U} \equiv u_\mu u^\mu
= -f\,(u^t)^2 + \frac{(u^r)^2}{f} + r^2 (u^\phi)^2 ,
\end{align}
where the velocity components are given by
Eqs.~(\ref{eq181})--(\ref{eq183}). A physically admissible massive
trajectory requires $\mathcal{U}<0$. The value $\mathcal{U}=0$
corresponds to the null boundary, and $\mathcal{U}>0$ would indicate a
spacelike tangent vector, that is, a superluminal regime in which the
massive-particle interpretation breaks down. In the spinless limit,
$u^\mu=p^\mu/\mu$ and $\mathcal{U}=-1$ exactly.

We first evaluate $\mathcal{U}$ on the ISCO solutions for
$-0.3\leq s\leq 0.3$ and $ g_s=0.1$. We find
\begin{align}
-1 \;\leq\; \mathcal{U}_{\rm ISCO} \;\leq\; -0.99997 ,
\end{align}
so the tangent vector is timelike and normalized to unity up to a
correction of order $10^{-5}$, which arises from the spin--curvature
terms in $K^\mu{}_\rho$.

\begin{figure}
\centering
\includegraphics[width=0.48\textwidth]{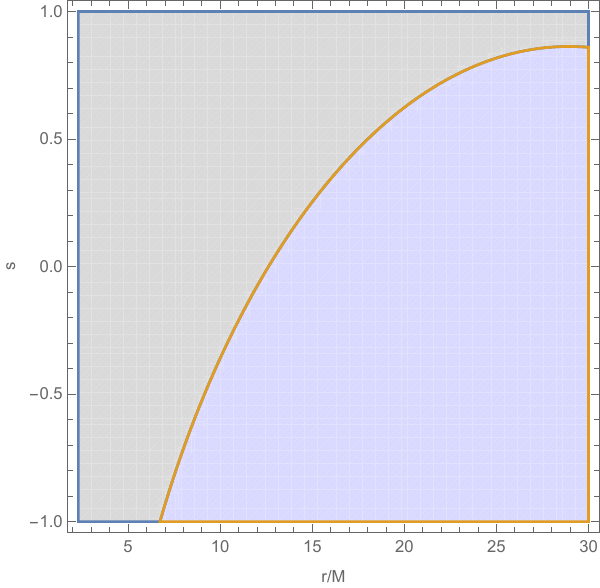}
\caption{Causal structure in the $(r,s)$ plane for $e=0.985$,
$\ell=4.5$ and $ g_s=0.1$. The gray region is forbidden
($\mathcal{R}<0$) and the blue region is allowed with a timelike
tangent vector ($\mathcal{U}<0$). The superluminal region
($\mathcal{U}\ge 0$) is empty. The singular curves $\mathcal{M}=0$ and
$\mathcal{D}=0$ do not enter the plotted domain. The vertical edge at
$r=30M$ is the boundary of the plot, not of the allowed region.}
\label{fig6}
\end{figure}

To go beyond the ISCO, Fig.~\ref{fig6} maps the $(r,s)$ plane for
fixed $e=0.985$, $\ell=4.5$ and $ g_s=0.1$. The plane splits into
three regions:
\begin{itemize}
\item the \emph{forbidden region}, where the radicand of $u^r$ is
negative, $\mathcal{R}(r)<0$, i.e.\ $e<V_{\rm eff}(r)$ and the motion
is not real;
\item the \emph{timelike region}, where $\mathcal{R}(r)\ge 0$ and
$\mathcal{U}<0$;
\item the \emph{superluminal region}, where $\mathcal{R}(r)\ge 0$ and
$\mathcal{U}\ge 0$.
\end{itemize}
The boundary of the allowed region is the turning point
$\mathcal{R}(r)=0$. Its inner branch is the periapsis, which moves
outward as $s$ grows. For the parameters of Fig.~\ref{fig6} it lies at
$r\simeq 10.4M$ for $s=-0.3$ and at $r\simeq 15.5M$ for $s=+0.3$, so
the aligned configuration ($s<0$) approaches the black hole more
closely. The outer branch (apoapsis) lies beyond the plotted range.

No superluminal region appears anywhere in the allowed domain, and the
critical-spin search, carried out for $-3\le s\le 3$ and radii
$2.5M\le r\le 20M$, finds no root of $\mathcal{U}=0$. The only
restriction is therefore the reality condition $\mathcal{R}\ge 0$. It
also bounds the spin from above: the two turning-point branches merge,
and the allowed region closes, at $s_{\max}\simeq +0.86$ for these
values of $e$ and $\ell$. Above $s_{\max}$ no bound motion exists at any
radius. The threshold depends strongly on the energy, for example
$s_{\max}\simeq -0.35$ at $e=0.975$ and $s_{\max}\simeq +2.0$ at
$e=0.99$. Consequently, in the range $-0.3\leq s\leq 0.3$ considered
above the tangent vector remains strictly timelike, and no superluminal
regime is encountered.

\section{Conclusions}\label{Conclusions}

In this paper we studied the motion of a spinning test particle interacting with a background scalar field in the Bocharova--Bronnikov--Melnikov--Bekenstein spacetime. The scalar interaction was introduced through a position-dependent effective mass. Within the pole--dipole approximation, using the Mathisson--Papapetrou--Dixon formalism with the Tulczyjew--Dixon spin supplementary condition, we derived a generalized set of equations of motion. The scalar field  modifies the momentum equation by a force proportional to the gradient of the effective mass, while the spin evolution equation keeps its standard form and the spin magnitude remains conserved along the worldline.

For equatorial motion with the spin perpendicular to the orbital plane, we obtained the conserved energy and angular momentum, the radial equation of motion, and the effective potential. The scalar coupling enters the dynamics in two ways: through the effective mass and through the effective specific spin $\sigma=s/\mu$. Consequently, the scalar field affects both the direct scalar force and the strength of the spin--curvature interaction. For negative coupling the effective mass vanishes at $r_*=M(1-g_s)$, which bounds the region where the model is valid.

The effective potential shows that both the spin and the scalar coupling strongly influence the strong-field region. With our sign convention, positive $s$ (spin anti-aligned with the orbital angular momentum) raises the potential barrier, whereas negative $s$ (aligned spin) lowers it. Likewise, positive $g_s$ raises the barrier, while negative $g_s$ lowers it and produces a deeper minimum at intermediate radii. These differences vanish far from the black hole, where the scalar field decays and the potential approaches the rest-energy limit.

For circular orbits, increasing $s$ lowers the specific angular momentum required at a given radius and raises the circular-orbit energy, so anti-aligned circular configurations are less strongly bound than aligned ones. Increasing $g_s$ also lowers the required angular momentum, but the energy depends on $g_s$ nonmonotonically. This reflects the competition between the effective-mass contribution and the modified spin--curvature interaction; in particular, negative coupling enhances the effective spin and can give larger circular-orbit energies than the minimally coupled case. The extrema of $\ell_c(r)$ and $e_c(r)$ coincide with the marginally stable orbit.

The innermost stable circular orbit moves outward as either $s$ or $g_s$ increases, while its specific angular momentum decreases and its specific energy increases, so the marginally stable orbit becomes less tightly bound. The scalar coupling has a stronger influence on the ISCO energy, whereas the spin produces a more visible change in its radius. Aligned spin ($s<0$) allows stable circular motion closer to the black hole. Within the parameter ranges considered, the ISCO remains energetically bound.

We also derived the momentum--velocity relation, which is required because the four-momentum of a spinning particle is not parallel to its tangent vector. It was obtained in closed algebraic form with contributions from the spin--curvature coupling and the scalar-field gradient, and it reduces to $u^\mu=p^\mu/\mu$ when the spin vanishes. Numerical integration of the trajectories showed that reversing the spin orientation changes the orbital shape, the periapsis and apoapsis, and the deflection accumulated during infall: aligned spin allows a deeper approach, while anti-aligned spin keeps the particle farther out. Hence the sign of the spin, and not only its magnitude, affects the motion.

Finally, we examined the causal character of the motion. The tangent vector remains timelike ($\mathcal{U}<0$, with $\mathcal{U}$ equal to $-1$ up to corrections of order $10^{-5}$) at the ISCO, and a scan of the $(r,s)$ plane for fixed $e$, $\ell$ and $g_s$ found no superluminal region in the tested range. The only restriction on the motion comes from the reality condition $\mathcal{R}\ge0$, which also imposes an energy-dependent upper bound on the spin: the allowed region closes at a maximal $s$, so that no bound motion exists above it.

The main limitations of the study are the pole--dipole approximation, which requires the spin length to be small compared with the curvature scale; the treatment of the particle as a test body without backreaction or self-force; the restriction to equatorial motion with spin perpendicular to the orbital plane; and the finite-parameter numerical scan underlying the causal analysis. Future work could extend the analysis to non-equatorial orbits, other spin supplementary conditions, and possible astrophysical signatures in scalar-tensor environments.

\acknowledgements{This research was funded by the National Natural Science Foundation of China (NSFC) under Grant No. U2541210. }

\bibliography{References} 

\end{document}